# Skin formation in ferroelectrics, relaxors, and related materials

Gobinda Das Adhikary[1], Deepak Sharma[1], Dereje Bekele Tekliye[1], Anil Adukkadan[1], Gopalakrishnan Sai Gautam[1], Stefano Checchia[2], John Daniels[3], Rajeev Ranjan[1*]

[1]Department of Materials Engineering, Indian Institute of Science, Bangalore-560012, India.

[2]European Synchrotron Radiation Facility, 71, Avenue des Martyrs, 38000-Grenoble, France.

[3]School of Materials Science and Engineering, UNSW Sydney, Kensington, 2052-Sydney, Australia.

.

## Abstract

Ferroelectric and relaxor ferroelectric materials are central to a range of technologies, from compact actuators to high-energy-density capacitors. A long-standing puzzle in these materials is the observation of a distinct crystallographic structure in a thin "skin" region near the surface. Despite decades of study, the physical origin of this skin layer and the conditions governing its formation have remained unclear. Here, we identify residual biaxial stress as the common principle underlying the formation of skin region across diverse ferroelectric and relaxor systems. We demonstrate that the skin region exhibits distinct characteristics depending on the parent material - relaxor ferroelectrics develop a conventional ferroelectric surface, normal ferroelectrics form a textured ferroelectric layer, and paraelectric materials may become ferroelectric at the surface. We show that such a residual stress increases the local Curie temperature and can only be removed by annealing above the recrystallization temperature, which is typically far higher than the ferroelectric transition temperature. This understanding is crucial for accurately interpreting surface-sensitive measurements across a wide range of ferroelectric-ferroelastic systems. It also presents an opportunity to intentionally engineer biaxial residual stress as a design strategy for enhancing the properties of a wide range of functional materials.

*corresponding author: rajeev@iisc.ac.in

The strong coupling between electrical and mechanical responses in ferroelectric and relaxor ferroelectric materials underpins their expanding technological importance. Applications of these materials include compact actuators, ultrasonic transducers, sensors, and high-energy-density capacitors [1]. Over several decades, the development of piezoelectric ceramics has expanded from primarily lead zirconate titanate (PZT) compositions to encompass a diverse family of materials, including lead-based relaxor ferroelectrics such as $Pb(Zn_{1/3}Nb_{2/3})O_3$ (PZN), $Pb(Mg_{1/3}Nb_{2/3})O_3$ (PMN), and their binary and ternary solid solutions [2], as well as lead-free compositions based on $Na_{0.5}Bi_{0.5}TiO_3$ (NBT), $(K,Na)NbO_3$ (KNN) and $BaTiO_3$ (BT) and their solid solutions [3]. Despite this progress, a long-standing observation common to many of these materials has remained without satisfactory explanation - the presence of a distinct crystallographic structure in a thin layer near the surface, commonly referred to as a "skin layer” [4-9].

Several studies have examined single crystals of relaxor ferroelectrics based on PZN and PMN, revealing that the surface exhibits a rhombohedral or tetragonal crystal structure (ferroelectric), while the interior displays an average cubic crystal structure (relaxor ferroelectric) [4, 5]. This phenomenon is not limited to single crystals. A skin layer with a non-cubic crystal structure overlying a pseudocubic phase has also been observed in polycrystalline Pb-free relaxor ferroelectrics [6]. The origin of such skin layers has been the subject of many hypotheses, including random electric fields [7], compositional differences between surface and bulk regions [8], structural distortions near the surface to compensate for subsurface polarization [9], and oxygen-defect-driven chemical stress accumulation [6]. Although less frequently reported, skin layers have also been observed in normal ferroelectric materials, such as $BiFeO_3$ [10] and $BaTiO_3$ [11]. Beyond ferroelectrics and relaxor ferroelectrics, observations of critical phenomena at two distinct length scales near structural phase transitions are also generally associated with the presence of a skin layer [12-15]. Whether these diverse manifestations of the skin effects across different materials represent intrinsic features of their respective surfaces or share a common physical origin has remained an open question for several decades.

During materials fabrication, the surfaces of bulk ferroelectric and relaxor ferroelectrics (either in single crystal or polycrystalline forms) are generally ground and polished to remove material that was exposed during high-temperature synthesis. At the micron scale, the grinding process involves a highly dynamic, complex stress field, comprising an uncontrolled combination of normal and shear stresses. This results in localised elastic-plastic deformation, fracture, and material removal at the surface. Given that the material beneath the ground surface remains undeformed, the thin plastically deformed region necessarily exists in a state of residual biaxial compression in the plane of the surface (Fig. 1a, b). While this is recognised in structural ceramics and glasses where its effects may be either detrimental or beneficial depending on the intended structural application [16, 17], the possibility of an existence of surface biaxial residual stress and its implications on the properties of bulk functional materials, where emphasis is more on electrical and magnetic properties, is largely ignored due to limited awareness and a lack of comprehensive understanding regarding the nature and magnitude of such stresses. While we investigate here these aspects for ferroelectrics and related materials, the understanding developed is generic, applicable to all types of functional solids.

In the normal ferroelectric category, we examine $Pb(Zr_{0.45}Ti_{0.55})O_3$ (PZT45), $Pb(Zr_{0.52}Ti_{0.48})O_3$ (PZT52), $Pb(Zr_{0.6}Ti_{0.4})O_3$ (PZT60), and $BaTiO_3$ (BT). While PZT45 and BT serve as models of tetragonal ferroelectrics, PZT60 is a representative of a rhombohedral ferroelectric [18]. PZT52 is also a tetragonal ferroelectric but is proximate to a tetragonal–rhombohedral structural instability, commonly referred to as the morphotropic phase boundary (MPB) composition [15]. In the relaxor ferroelectric category, we examine $0.8Na_{0.5}Bi_{0.5}TiO_3$–$0.2K_{0.5}Bi_{0.5}TiO_3$ (NBT-20KBT) as a representative of a nonergodic relaxor [19], and $0.74Na_{0.5}Bi_{0.5}TiO_3$ –$0.26SrTiO_3$ (NBT-26ST) as a representative of an ergodic relaxor [20]. For completeness, we also examine a paraelectric composition, $Ba_{0.6}Sr_{0.4}TiO_3$ (BT-40ST) [21]. Below we provide conclusive evidence that a residual biaxial stress is the common physical origin underlying skin layer formation across this diverse range of relaxor and ferroelectric systems.

## Creation of the skin

We performed manual grinding (Fig. 1a,b) using commercially available emery papers (see supplementary videos SV1, SV2, SV3). A series of experiments with varying grit sizes and grinding times were performed to optimize the conditions for obtaining maximum skin effect. We found the maximum effects with the use of grit sizes in the range 200–600 (Fig. S1b, c & Fig. S3b, c). Use of progressively finer grits (> 600) resulted in progressively weaker effects. We found that neither the duration of grinding nor the manner of grinding (random or unidirectional) significantly influenced the outcome (Figs. S1–S3). This assures reproducibility of the phenomenon irrespective of the slight variations in the process. Below, we present the nature of skin layers developed in different material systems.

First, we present the generic features of surface grinding and the proof of biaxial residual stress that develops as a consequence on the tetragonal ferroelectric PZT45. Optical profilometry revealed that the unground (as-sintered) surface exhibits a roughness of ~3 µm (Fig. 1c). This increases to ~12 µm after grinding (Fig. 1d). Grains that were visible in the scanning electron microscope (SEM) images before grinding are no longer distinct due to the formation of extensive scratches (Fig. S4b) after the grinding operation. Most importantly, laboratory X-ray (Cu $K\alpha_1$ radiation) diffraction measurement (in reflection geometry) reveals increased intensity of the 002 tetragonal Bragg peak relative to the 200 peak (Fig. 1e, f), confirming an increased population of *c*-domains oriented perpendicular to the ground surface (Fig. 1g, h). Typically, such a switching of the *c*-domains in polycrystalline tetragonal ferroelectric is observed during or after application of an electric field perpendicular to the surface [22]. Here, since no electric field was applied, the increased population of *c*-domains normal to the surface can only result from an in-plane compressive stress that forces the *c*-domains out of the “free” surfaces [23].

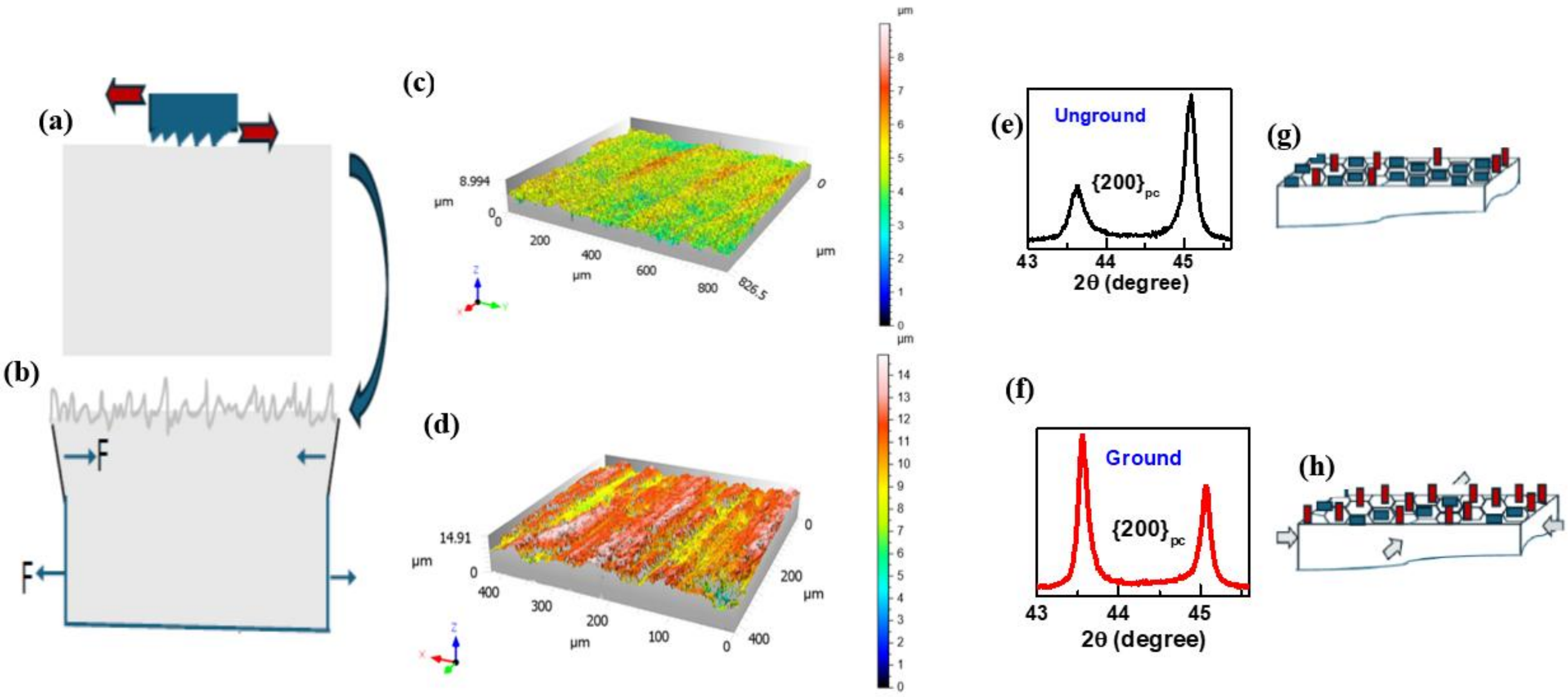

Figure 1. **Surface grinding induces biaxial residual stress and ferroelastic domain switching in tetragonal PZT45.** *(a, b) Schematics illustrating the grinding process and the resulting residual stress state. Plastic deformation of surface grains, constrained by the undeformed bulk, creates in-plane biaxial compression at the surface. (c, d) Optical profilometry of unground (c) and ground (d) surfaces, showing increased roughness from ~3 µm to ~12-15 µm. (e, f) Laboratory X-ray diffraction (Cu $K_\alpha$, reflection geometry) of the pseudocubic $\{200\}_{pc}$ Bragg peak before (e) and after (f) grinding. The enhanced 002 peak intensity after grinding indicates preferential orientation of tetragonal c-domains perpendicular to the surface. (g, h) Schematic of domain configurations: random orientation*

*in unground material (g) versus stress-induced ferroelastic c-domain alignment normal to the ground surface (h).*

## Different manifestations in the skin layers

In Fig. 2, we demonstrate the different manifestations in the skin layers of different material systems. Like PZT45 (Fig. 1f, Fig. S4), the ground surface of tetragonal BT also exhibits an increased population of *c*-domains normal to the surface (Fig. 2a, Fig. S5). In addition to domain switching, the tetragonal ferroelectric PZT52 in proximity of the MPB (Fig. S6b), also develops rhombohedral distortion (evident from the significant asymmetry developed in the $\{111\}_{pc}$ profile (Fig. 2c)). In the rhombohedral ferroelectric PZT65 (Fig. S6a), the increased intensity of the 1 1 1 rhombohedral peak relative to that of $1\ 1\ \overline{1}$ (Fig. 2b), confirms increased population of the $[111]_R$ rhombohedral ferroelastic domains perpendicular to the surface. The nonergodic relaxor ferroelectric NBT-20KBT (Fig. S6c), the surface grains

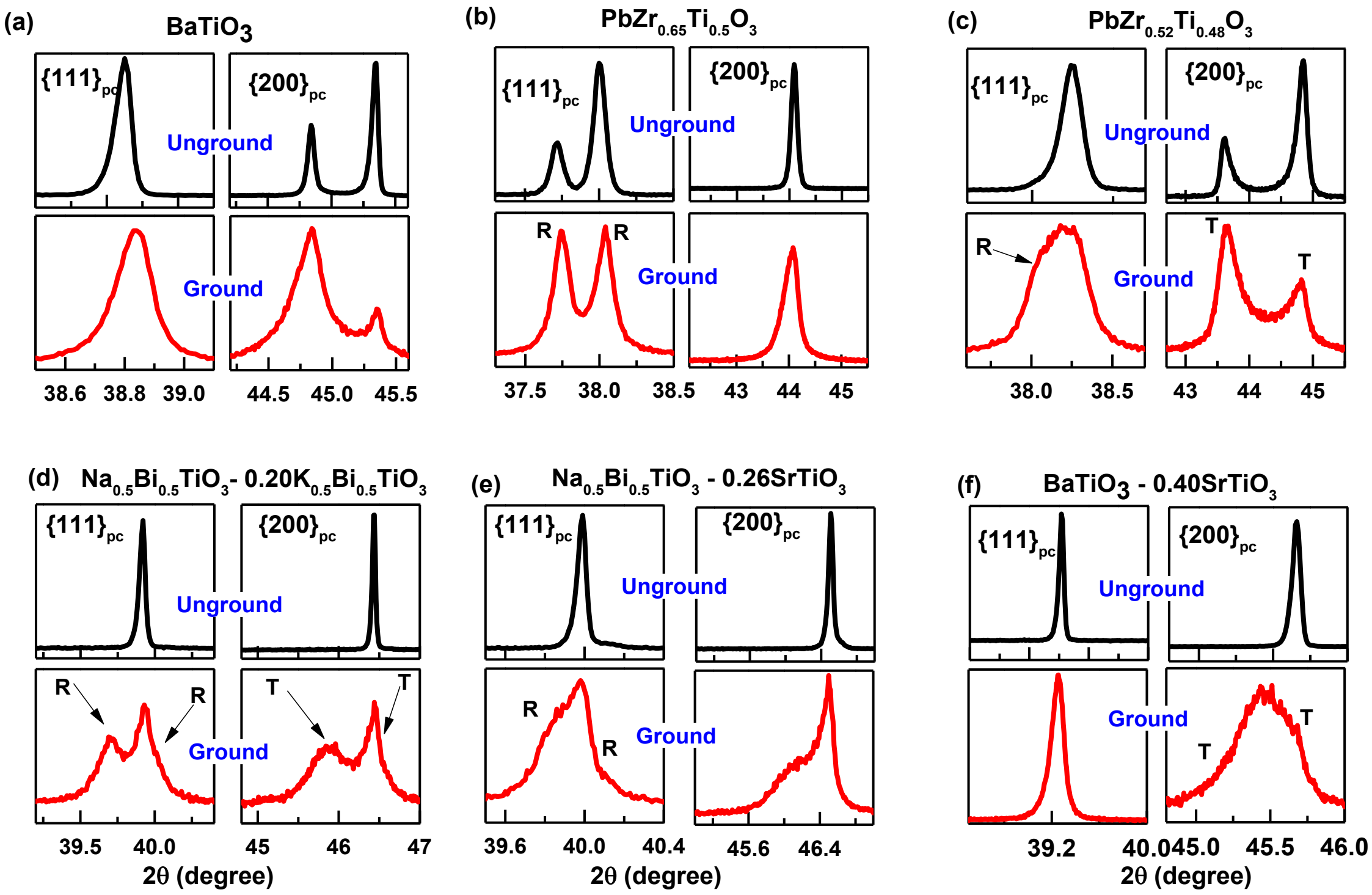

**Fig. 2**: **Manifestations due to surface residual stress.** *(a-f) Comparison of pseudocubic $\{111\}_{pc}$ and $\{200\}_{pc}$ Bragg profiles before and after surface grinding of (a) $BaTiO_3$ (BT), (b) $PbZr_{0.65}Ti_{0.35}O_3$(PZT65), (c) $PbZr_{0.52}Ti_{0.48}O_3$ (PZT52), (d) $Na_{0.5}Bi_{0.5}TiO_3$-$0.20K_{0.5}Bi_{0.5}TiO_3$(NBT-20KBT),*

*(e) $Na_{0.5}Bi_{0.5}TiO_3$-0.26$SrTiO_3$ (NBT-26ST), and (f) $BaTiO_3$-0.40$SrTiO_3$ (BT-40ST). R and T indicate peaks corresponding to rhombohedral and tetragonal phases, respectively.*

of which exhibit a cubic-like (CL) average structure before grinding (Fig. 2d), shows a coexistence of tetragonal and rhombohedral ferroelectric structures after introducing the biaxial residual stress. We found a similar transformation (Fig. 2e) in the ergodic relaxor ferroelectric NBT-26ST (Fig. S7). The paraelectric system BT-40ST (Fig. S8), the surface grains of which exhibit a cubic structure before grinding, too develops a non-cubic distortion after grinding (evident from the asymmetry developed in the $\{200\}_{pc}$ singlet profile (Fig. 2f).

## Depth profiling the skin region

The skin layer and its effect is expected to be graded region that starts with a significantly large roughness (lesser material density) at the top and ends with an undeformed region underneath. The laboratory X-ray diffraction measurements in the reflection geometry (Fig. 3a), cannot capture this structural/microstructural heterogeneity as the diffracted beam reaches the detector from both the less-dense rough region and the denser regions. We captured the depth dependent heterogeneity of the skin region on a micron scale, by performing high energy synchrotron x-ray diffraction measurements with micro-focused (~ 1 μm height × 150 μm width) beam in transmission geometry. Measurements were performed at the ID15A beamline facility of the ESRF (see Methods in the Supplementary Materials). Starting from the first interaction of the synchrotron X-ray beam with the specimen (rectangular bar-shaped ~1.5 mm in length/breadth and ~ 1 mm height/thickness) diffraction data were collected as the specimen moved up in the +z direction in steps of 1-micron (see Methods in the Supplementary Materials). The azimuth ($\Psi$) angle (the angle between the scattering vector and the surface normal) dependent data collection by the area detector offers opportunity to measure directly the changes in unit cell parameters oriented at different angles relative to the surface under biaxial residual stress.

We performed the depth scan diffraction measurements on PZT45 and BT (Fig. S9, S10). For direct reference we also collected depth-dependent diffraction data on unground surfaces (as-sintered specimens) of the same specimen, Fig. S9b. Diffraction data for $\Psi = 0^0$ (Fig. 3d) reveal a depth dependence of the switched tetragonal domains fraction ($\eta_{002}$). In the first ~4 microns, $\eta_{002}$ is insignificantly small (~0.15); it increases sharply in the region 4-10 microns. Beyond 10 microns $\eta_{002}$ decreases and becomes zero at a depth ~ 15 microns, Fig.

3d. The skin region is therefore confined to ~ 15 microns. The less lateral mutual clamping of the grains in the roughest region (0-4 microns) precludes built-up of the biaxial residual stress. Only when the incident synchrotron beam sees grains connected continuously (in the lateral directions), the biaxial residual stress and its effects built up. That this happens at a depth of ~ 10 microns is consistent with the roughness estimated using the optical profilometer (Fig. 1d).

The compressive biaxial residual stress induced in the skin region not only switches the ferroelectric-ferroelastic domains (shown above) out of the surface plane but can, in principle, also contract the unit cell axes oriented parallel to the surface plane. This can be measured from the diffraction data collected in the $\Psi = 90^0$ azimuth (Fig. S10). Consistent with the domain switching fraction profile (Fig. 3d), we observed a depth-dependent contraction in the $a$-parameter in the $\Psi = 90^0$ azimuth, with maximum contraction at ~10 microns (Fig. 3e). The $c$-parameter, on the other hand, exhibits no perceptible depth dependent contraction, Fig. 3f, suggesting that, under compression, the $c$-axis is stiffer in comparison to the $a$-axis of the tetragonal cell. The diffraction data in the $\Psi = 0^0$ azimuth, on the other hand, suggests elongation of the $c$-parameter, with maximum elongation at a depth of ~10 microns (Fig.3g). The $a$-parameter shows no perceptible depth dependence in this ($\Psi = 0^0$) azimuth (Fig 3h). The depth-dependent variations of the $a$ and $c$ lattice parameters measured in the two orthogonal azimuths complement each other. The relatively higher compressibility of the $a$-axis (in the surface plane) is related to the ease with which the $c$-axis can elongate (out of the surface). Also, since it is relatively difficult to compress the (polarization) $c$-axis, Fig. 3h, the (anticipated) elongation of the $a$-axis out of the surface plane ($\Psi = 0^0$) is not perceptible (Fig. 3f). Experiments performed on $BaTiO_3$ (BT) revealed a similar outcome (Fig. S11).

Considering the normal (to the surface) stress ($\sigma_3$) to be zero in the thin skin region, and ignoring shear components, the $c$-strain ($\varepsilon_3 = \Delta c/c_{bulk}$) can be related to the $a$-strain ($\varepsilon_1$) as $\varepsilon_3 = -(2C_{13}/C_{33})\varepsilon_1$, where $C_{ij}$ are the stiffness coefficients (see Supplementary Materials for details). $c_{bulk}$ is the bulk $c$ -parameter measured at depths (> 15 microns) where biaxial residual stress effects have vanished. The in-plane residual stress ($\sigma_1$) can be approximated (see the Supplementary Materials for details) by

$$\sigma_1 = -[(C_{33}/2C_{13})(C_{11} + C_{12}) - C_{13}]\varepsilon_3.$$

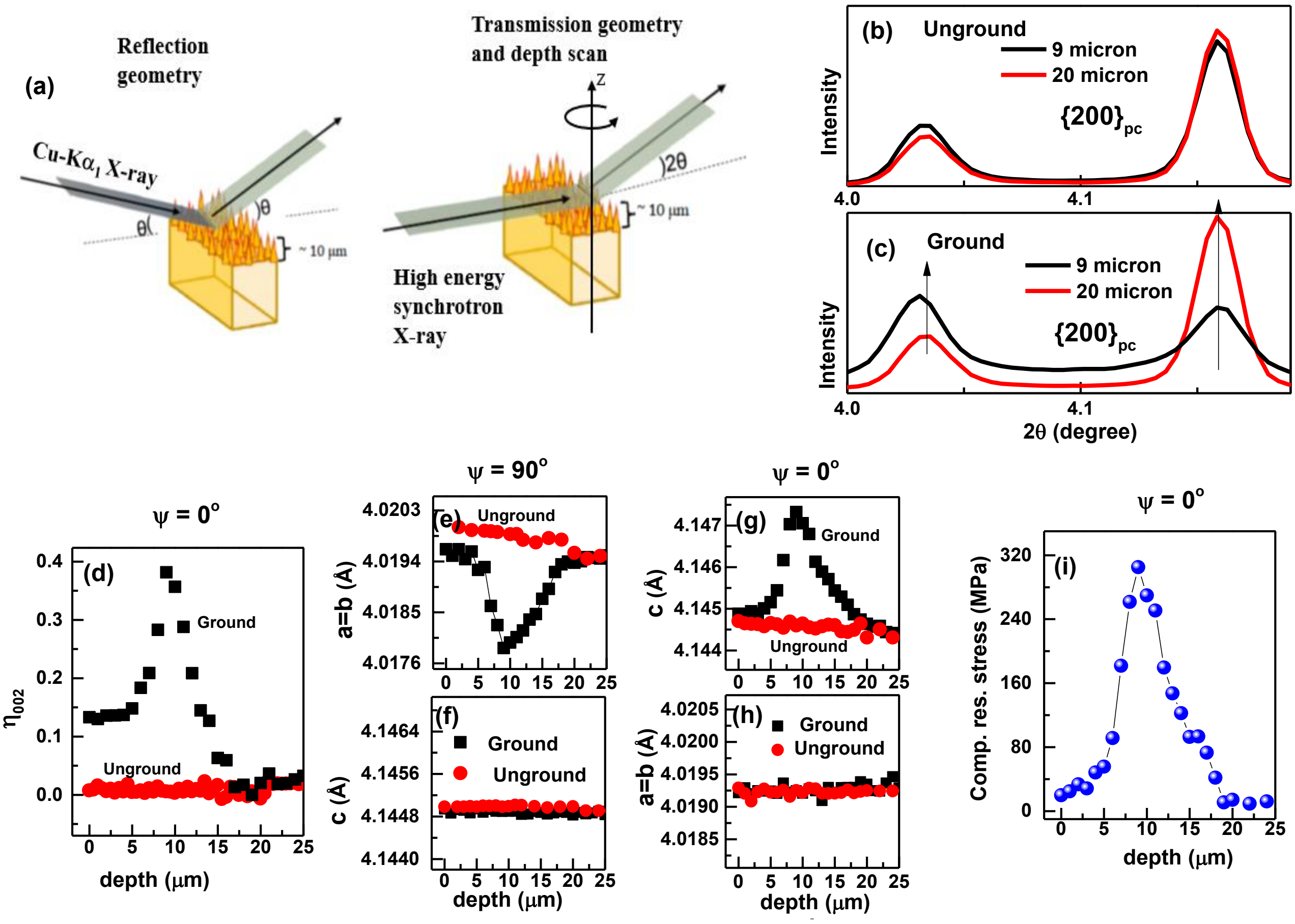

**Fig. 3**. **Depth profiling of residual stress** *(a) Schematic diagram of laboratory-based X-ray (Cu Kα radiation) diffraction measurement in reflection geometry (right side), and Schematic of the depth-dependent high-energy synchrotron X-ray diffraction measurement in transmission (left side). Both and exaggerate the surface roughness. (b, c) shows the pseudocubic $\{200\}_{pc}$ Bragg profile obtained from diffraction from a depth of 9 microns and 20 microns of unground (b) and surface-ground PZT45 (c) at $\Psi = 0^0$. (d) shows the depth dependence of the switching fraction of tetragonal ferroelastic domains for $\Psi = 0^0$. (e, f) show the depth dependence of a=b-parameter(e) and c-parameter (f) for $\Psi = 90^0$. (g, h) show the depth dependence of c-parameter (g) and a=b-parameter(h) for $\Psi = 0^0$. (i) shows depth distribution of the residual stress for $\Psi = 0^0$.*

We calculated the different elastic constants $C_{ij}$ of tetragonal PZT using first-principles calculations. For convenience, we performed calculations on a $2 \times 2 \times 2$ supercell (40 atoms), corresponding to the composition $PbZr_{0.5}Ti_{0.5}O_3$. We considered the lowest energy configuration from among a total of 10 different possible Zr-Ti orderings (Fig. S12). The elastic properties were calculated by varying the strains, ranging from -0.5% to +0.5% in increments of 0.1% (ensuring the applied strain remained within the linear elastic regime; see Figs. S13 and S14). For the tetragonal PZT the six symmetrically unique elastic constants ($C_{11}$, $C_{33}$, $C_{44}$, $C_{66}$, $C_{12}$, and $C_{13}$) were determined (Table S1) by applying a unique deformation matrix and expanding the total energy of the system as a Taylor series with respect to the applied strain [24], where the elastic constants are usually inferred from the second derivative of the energy vs. strain relationship. The maximum *c*-strain ($\varepsilon_3$) is 0.0008 at a depth of ~ 10 microns (Fig. 3e). Using the elastic constants obtained from our first principles calculations (Table S1), the maximum in-plane residual stress $\sigma_1$ in the surface ground PZT45 is ~300 MPa at a depth of ~ 10 microns (Fig. 3i). A similar analysis revealed maximum biaxial residual stress ~ 100 MPa at a depth of ~ 8 microns in the skin region of surface ground $BaTiO_3$ (Fig. S11c-f). The value of the residual biaxial stress determined in this manner is the minimum observable stress and not the total biaxial residual stress.

## Skin in relaxor ferroelectrics

Next, we examine the depth dependent changes in the skin region of the nonergodic relaxor ferroelectric NBT-20KBT (Fig. S15a, b), and the ergodic relaxor ferroelectric NBT-26ST (Fig. S15c-e). The singlet nature of both the $\{111\}_{pc}$ and $\{200\}_{pc}$ profiles at all depths (Fig. 15b) of the unground NBT-20KBT confirms a uniform cubic-like (CL) structure of the grains at the surface as well as the interior regions. That is, the unground surface has no skin layer. After grinding the surface, split develops in both $\{111\}_{pc}$ and $\{200\}_{pc}$ pseudocubic profiles (Fig. 4a, b), confirming transformation of the CL (relaxor phase) phase to a coexistence of rhombohedral (R) and tetragonal (T) ferroelectric (FE) phases. A severe overlap of the Bragg reflections corresponding to the R, T, and CL phases, however, makes it impossible to quantify the fraction of this transformation. To get a sense of the depth dependence of the CL→ R+T transformation, we parameterize the $\{200\}_{pc}$ doublet profile by taking the intensity ratio of the tetragonal $002_T$ peak (which does not overlap with peaks of the R and CL phases) and the $200_{CL}$ CL peak (which overlaps severely with the tetragonal $200_T$ and rhombohedral $200_R$ peaks), Fig. 4c. Similarly, we parameterize the $\{111\}_{pc}$ profile by taking the intensity ratio of the rhombohedral $111_R$ peak (which does not overlap with tetragonal $111_T$ and $111_{CL}$ peaks) with respect to the intensity of the $(111)_{CL}$ peak (which severely overlaps with tetragonal $111_T$ and rhombohedral $(1\ 1\ \bar{1})_R$. Both the intensity ratios are small until a depth of ~5 microns (Fig. 4c). They increase dramatically, reaching a maximum at ~ 8 microns. Beyond 8 microns, the fraction of the FE phases decreases again and approaches zero at ~ 12 microns. We observe a similar trend in the skin region of the ergodic relaxor system NBT-26ST (Figs. S15c and d). The non-cubic structure (ferroelectric phase) of the surface and cubic-like (relaxor phase) interior of NBT-20KBT and NBT-26ST, exactly mimics the nature of the skin effects reported earlier in different relaxor systems [4-6, 25] suggesting that they likely share the same physical origin (biaxial residual stress) for the formation of the skin regions.

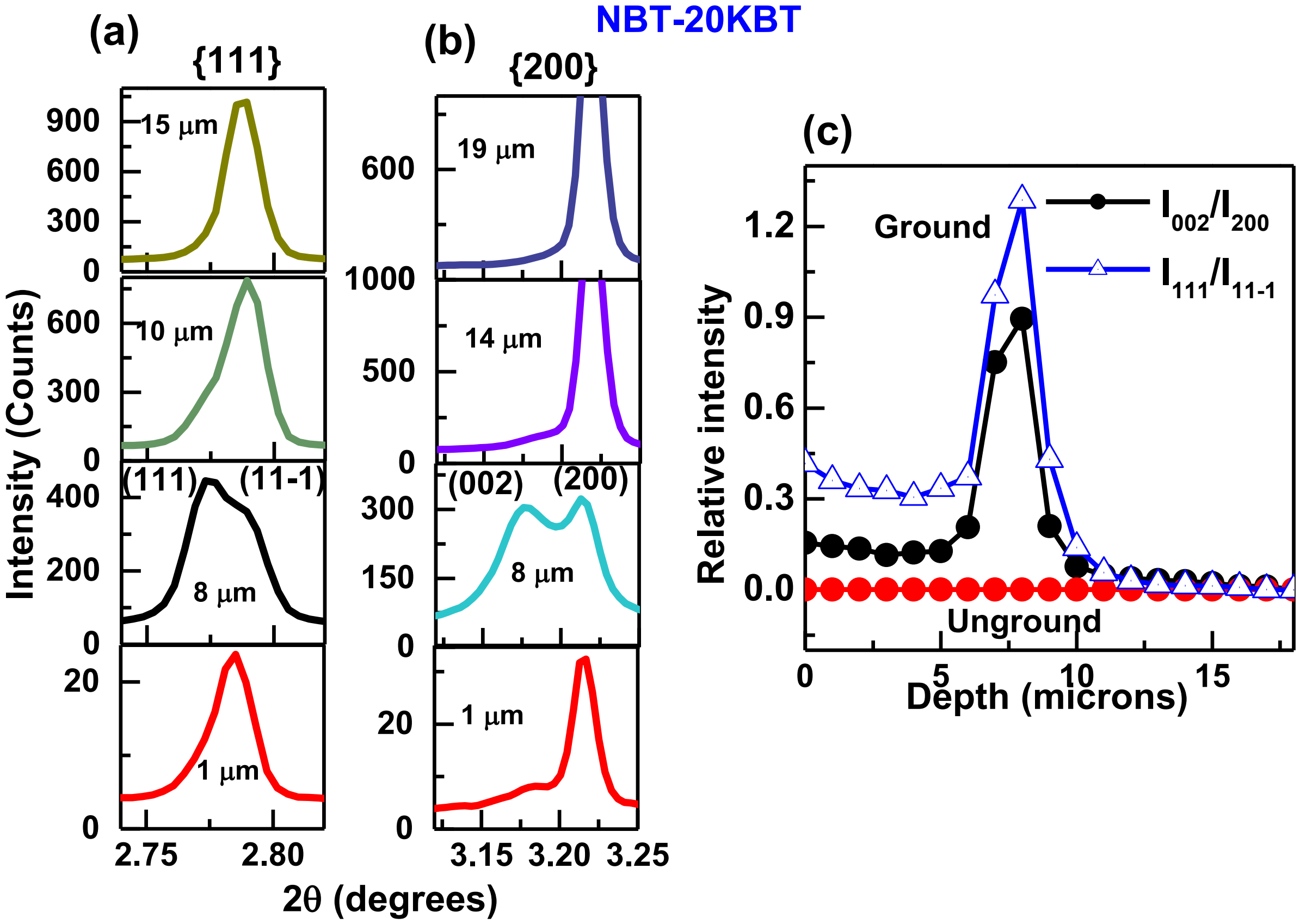

**Fig. 4**. **Depth profiling for relaxor** *(a, b) shows the pseudocubic $\{111\}_{pc}$ and $\{200\}_{pc}$ Bragg profile of diffraction patterns obtained from different depths of ground nonergodic relaxor NBT-0.20KBT. (c) variation of relative intensity of (002) and (200) tetragonal peaks and (111) and $(1\ 1\ \overline{1})$ rhombohedral peaks as a function of depth for ground and unground samples, shown in Fig. S15(a, b).*

## Implication on Curie point

Since the biaxial residual stress in the skin region not only increase the population of the ferroelectric-ferroelastic domains out of the surface plane, but also increase the tetragonality of such tetragonal unit cells (by compressing the a-axis in the plane and elongating the c-axis out of the surface plane), we anticipate this change to manifest in terms of the increased thermal stability of the polarization. We performed experiments on PZT45 and $BaTiO_3$ by grinding both surfaces of disc-shaped specimens and reducing the thickness to ~0.2 mm (to increase the volume fraction of the surface grains in the surface ground specimens). As evident from Fig. 5a, the Curie point of the PZT45 without the biaxial residual stress is 395 $^oC$. The corresponding value measured on the surface-ground PZT45 is 440 $^oC$ (Fig. 5a), i.e., 45 $^oC$ higher. Further confirmation was found in the high temperature x-ray diffraction measurements (Fig. 5b). While for the unground PZT45 the 002 and 200 tetragonal Bragg peaks merge (suggesting a cubic paraelectric phase) at ~ 400 $^oC$ (Fig. S16a), this merger completes above ~ 450 $^oC$ in the surface-ground PZT45 (Fig. 5b). Raman measurements reveal that biaxial residual stress hardens the mode at ~ 198 $cm^{-1}$. Its frequency is almost constant until 600 $^oC$, Fig. 5c. On the other hand, in the absence of the biaxial residual stress, the frequency of this mode drops abruptly at 400 $^oC$ while heating, Fig. 5d, Fig. S16b.

The ability of the biaxial residual stress to sustain polarization beyond the conventional Curie point is also evident from the survival of longitudinal piezoelectric charge coefficient ($d_{33}$) after thermal annealing a poled PZT45 disc with the skin region, Fig. 5e. In the absence of skin layer/region $d_{33}$ collapses abruptly at ~400 $^0C$ ($d_{33} = 0$ after annealing at 420 $^oC$). In contrast, the presence of skin region retains piezoelectricity even after annealing at 525 °C (~ 80 °C above the conventional Curie point of this composition). Like with PZT, the Curie point of $BaTiO_3$ without the skin region is 125 $^oC$ (Fig. 5f, Fig. S17). On introducing the skin region, $d_{33}$ survives until 180 $^oC$ (Fig. 5f-h); almost 55 $^oC$ higher than the Curie point of $BaTiO_3$. Interestingly, the high-temperature x-ray diffraction pattern continues to show a non-cubic structure until 210 $^oC$ (Fig. 5g). This suggests that, though the polarization in the skin region has disappeared (at 180 $^oC$), the biaxial stress persists and retains a non-cubic non-ferroelectric distortion until 210 $^oC$. The temperature regime 180 $^0C$ – 210 $^0C$ therefore represents a situation of uncoupling of the ferroelastic distortion from the ferroelectric polarization in presence of a biaxial residual stress. We also confirmed this feature in a high-temperature Raman study (Fig. 5h), which shows that the $B_1$+E(LO+TO) mode at ~300 $cm^{-1}$ persists up to 210 °C.

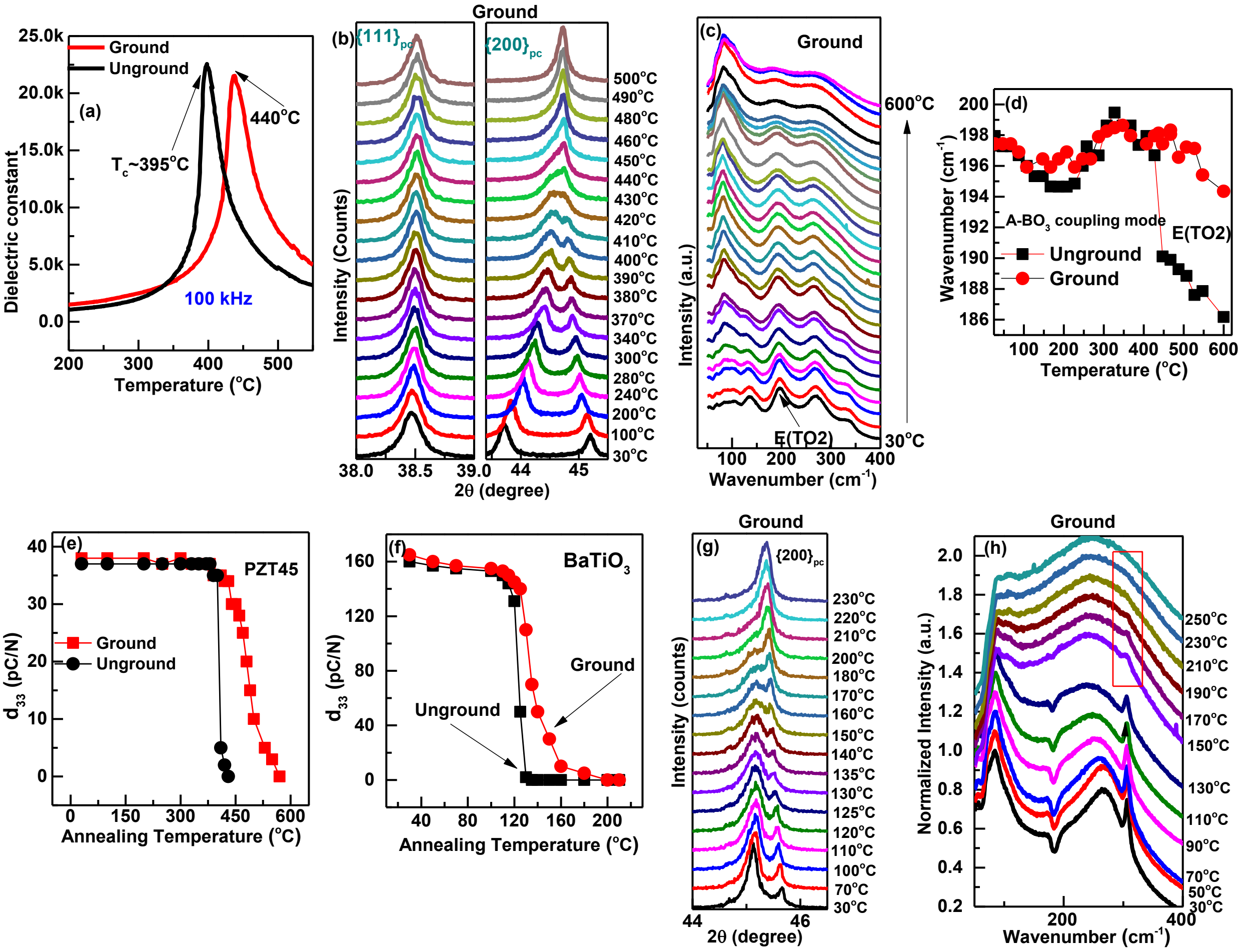

**Fig. 5: Thermal stability of polarization.** *(a) Comparison of the Curie point of PZT45 before and after surface grinding. (b) Temperature evolution of the $\{111\}_{pc}$ and $\{200\}_{pc}$ x-ray ($CuK\alpha_1$) Bragg profiles of surface-ground PZT45. The non-cubic distortion survives up to 460 $^0C$ in the surface ground grains. (c) Evolution of the Raman spectra of surface-ground PZT45 with temperature. (d) Temperature dependence of the E(TO2) Raman mode frequency of unground and surface-ground PZT45. (e) Piezoelectric charge coefficient ($d_{33}$) vs annealing temperature of unground and surface ground PZT45. Note the survival of $d_{33}$ well beyond the conventional Curie in the surface ground PZT45. (f) piezoelectric charge coefficient as a function of annealing temperature of unground and surface-ground poled $BaTiO_3$. Note the survival of $d_{33}$ well above the conventional Curie point of $BaTiO_3$ in surface-ground $BaTiO_3$. (g, h) Temperature evolution of the pseudocubic $\{200\}_{pc}$ x-ray Bragg profile (g) and Raman spectra (h) of surface-ground $BaTiO_3$. Note the signature of the survival of non-cubic peaks even up to 210 $^0C$ in both (g) and (h).*

## Eliminating the skin

Typically, in the literature on ferroelectrics and relaxor ferroelectrics, thermal annealing above the Curie point is recommended to randomize the domain configuration and/or remove residual stresses induced by grinding. Here, we demonstrate that the primary concern should be the material's recrystallization temperature, and not its Curie point. We performed combined X-ray diffraction (XRD) and scanning electron microscopy (SEM) measurements on the surface-ground disc of PZT45 after thermal annealing at different temperatures for 1 hour (Fig. 6a-d, Fig. S18). The fraction of the switched tetragonal domains ($\eta_{002}$) starts to decrease when annealed above 300 $^0$C (Fig. 6a). A random domain configuration, $\eta_{002} = 0$ (indicating absence of biaxial residual stress), is achieved only after annealing at ~ 700 °C. Microstructurally, the SEM image of the as-ground surface shows no distinct grains (Fig. 6b). Small new grains can be observed after annealing at 400°C (Fig. S18). When the annealing temperature is increased to 500 $^0$C, more new grains appear (Fig. 6c). The specimen annealed at 700 ºC exhibits new grains throughout the surface (Fig. 6d). This proves that the removal of biaxial residual stress/skin region requires thermal annealing to recrystallize the deformed surface grains. It is important to note that this temperature is not related to the Curie point of the materials.

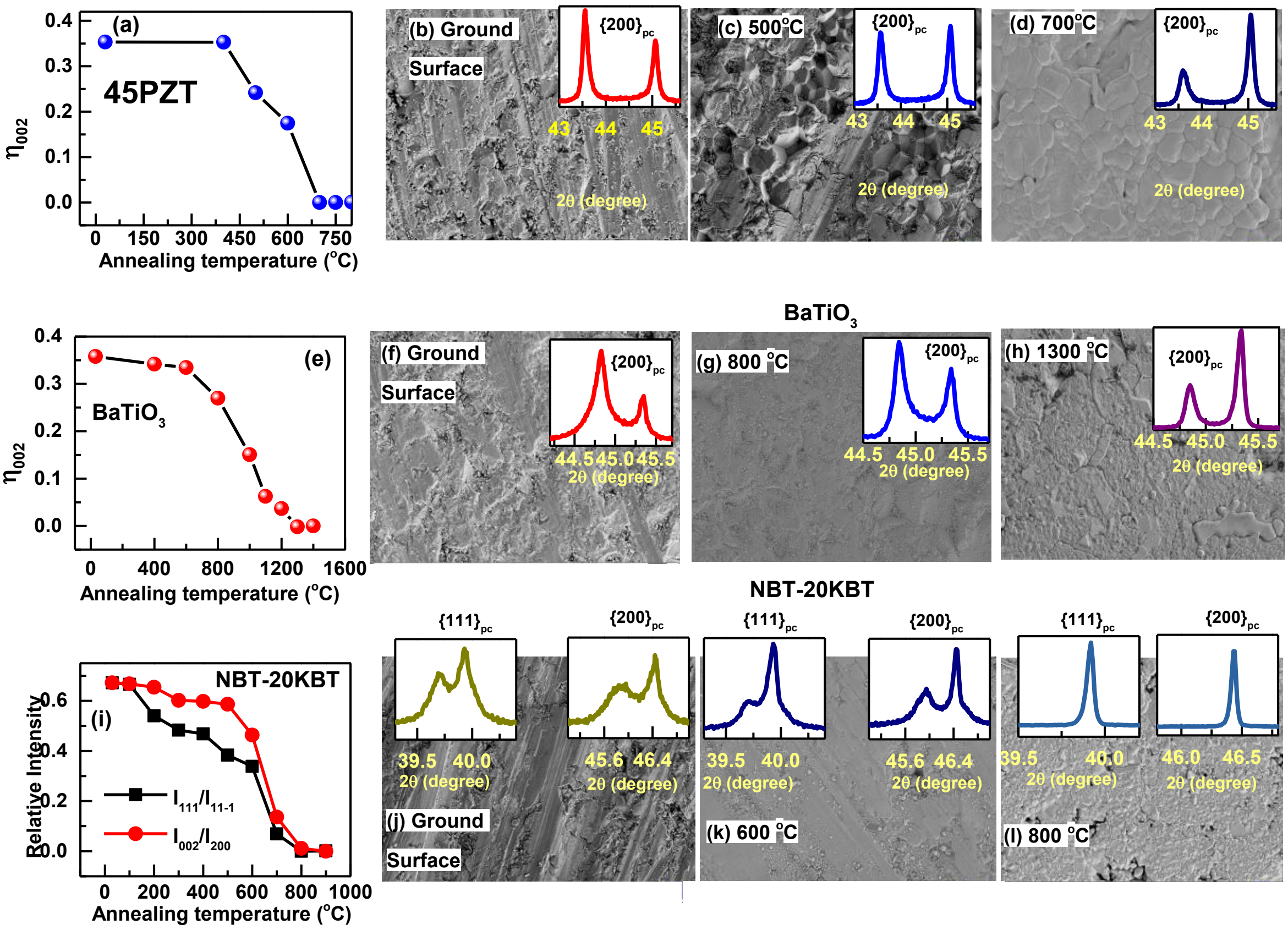

**Fig. 6**: **Relief of the surface residual stress.** *(a) tetragonal domain switching fraction as a function of annealing temperature of surface-ground PZT45. (b-d) SEM images of the as-ground surface of PZT45 (b) and after thermal annealing at 500 $^oC$ (c) and 700 $^oC$ (d). Note the development of new grains in all regions in (d). (e) shows the tetragonal domain switching fraction as a function of annealing temperature for $BaTiO_3$. (f-h) SEM images of $BaTiO_3$ for ground and after thermal annealing at 800 $^oC$ and 1300 $^oC$. (i) shows relative intensity of (002) and (200) peaks corresponding to ferroelectric tetragonal phase and (111) and (11-1) peaks corresponding to ferroelectric rhombohedral phase as a function of annealing temperature. (j-l)SEM images of NBT-0.20KBT for ground and after annealing at 600 $^oC$ and 800 $^oC$ .*

For $BaTiO_3$, the recrystallization temperature is fund to be ~1200 $^oC$ (Figs. 6e-h, & Fig S19), notably higher than the recrystallization temperature of PZT45 (700 $^0C$) and much higher than its own Curie point ($T_C$ of $BaTiO_3$ ~125 $^0C$). We performed a similar set of experiments on the surface-ground disc of nonergodic relaxor NBT-0.20KBT (Fig. 6i-l & Fig. S20) and ergodic relaxor NBT-26ST (Fig. S21) after thermal annealing at different temperatures for 1 hour. In both cases, the recrystallization temperature is ~800 °C (Fig. 61i) suggesting that skin region in these materials will survive if the heat treatment is performed below this temperature.

## Summary and outlook

The results presented here demand a change in our general perception regarding the origin of skin layers in ferroelectric and related materials. We show that the primary cause of skin formation is biaxial residual stress at the surface. The role of defects, if any, is of secondary importance. The types of defects formed and their relative concentrations depends on the processing conditions. In different solids, these defects can influence the degree of crystal plasticity [26] and thus the thickness and structure of the skin layer that results. A similar reinterpretation applies to the considerable variability in surface structures reported for relaxor ferroelectric single crystals, with different studies reaching conflicting conclusions about the nature of the skin layer [7-10]. In single crystals, the crystallographic orientation of the ground face determines the orientation relationship between the biaxial stress state and the crystal, which in turn governs which ferroelectric phase (if any) is stabilised at the surface. Studies examining different crystal faces of the same crystal may therefore be expected to observe different skin layer structures, even in nominally identical materials. Furthermore, our findings have direct implications for the accurate interpretation of surface-sensitive measurements routinely employed in functional materials research, including laboratory X-ray diffraction,

Raman spectroscopy, and scanning probe microscopies. In all these cases, surface preparation by grinding and polishing inevitably introduces residual stress. The magnitude of the stress will be determined by the grinding/polishing parameters and the material's susceptibility to plastic deformation. These results also present an opportunity: the intentional engineering of biaxial residual stress offers a pathway to enhance thermal stability and tailor the properties of a wide range of functional materials.

**Data availability statement:** The authors declare that the data supporting the findings of this study are available within the paper and its supplementary information files.

**Competing interests:** Authors declare no competing interest.

**Acknowledgments:** RR acknowledges the financial support from Anusandhan National Research Foundation (ANRF), and the Indian Institute of Science (IISc). The European Synchrotron Radiation Facility is acknowledged for provision of beamtime under proposal number MA-6069 (https://doi.org/10.15151/ESRF-ES-1465100316).

## Authors’ Contributions

R.R. and G.D.A led the overall work, planned and executed most of the experiments, and analysed the data. D.S. and A. A participated in specimen preparation. D. S. performed optical profilometry experiments. S. G. G and D. B. T performed first principles computation and calculated the elastic constants of PZT and BT. R.R., G.D.A. and J.D. discussed the overall results and participated in writing the manuscript. S.C. and J.D. planned the depth scanning measurements using high-energy synchrotron X-rays, and S.C., J. D. and R.R. conducted the experiments at the European Synchrotron Radiation Facility.

## References

[1] K. Uchino, Ferroelectric Devices, CRC Press (2018).

[2] S. E. Park and T. R. Shrout, J. Appl. Phys. **82**, 1804 (1997).

[3] A. R. Patterson et al., MRS Bulletin **43**, 600 (2018).

[4] K.H. Conlon, H. Luo, D. Viehland, J.F. Li, T. Whan, J.H. Fox, C. Stock and G. Shirane, Phys. Rev. B **70**, 172204 (2004).

[5] D. Phelan, E.E. Rodriguez, J. Gao, Y. Bing, Z.G. Ye, Q. Huang, J. Wen, G. Xu, C. Stock, M. Matsuura, P.M. Gehring, Phase Transit. **88**, 2832015 (2003).

[6] S. Kong, N. Kumar, S. Checchia, C. Cazorla, and J. Daniels, Adv. Funct. Mater. **29**, 1900344 (2019).

[7] C. Stock, D. Ellis, I. Swainson, G. Xu, H. Hiraka, Z. Zhong, H. Luo, X. Zhao, D. Viehland and R. Birgeneau, Phys. Rev. B: Condens. Matter Mater. Phys. **73**, 064107 (2006).

[8] K. L. Brown, C. P. Stockdale, H. Luo, X. Zhao, J. Li, D. Viehland, G. Xu, P. M. Gehring, K. Ishida and A. Hillier, J. Phys.: Condens. Matter, **30**, 125703 (2018).

[9] P. Gao, H.-J. Liu, Y.-L. Huang, Y.-H. Chu, R. Ishikawa, B. Feng, Y. Jiang, N. Shibata, E.-G. Wang and Y. Ikuhara, Nat. Commun. **7**, 11318 (2016).

[10] X. Mart, P. Ferrer, J. H.-Albillos, J. Narvaez, V. Holy, N. Barrett, M. Alexe, and G. Catalan, Phy. Rev. Lett. **106**, 236101 (2011).

[11] J. -H. Chen, B.H. Hwang, T.C. Hsu, H.Y. Lu, Mat. Chem. and Phys. **91**, 67 (2005

[12] J. Trenkler, P. C. Chow, P. Wochner, H. Abe, K. E. Bassler, R. Paniago, H. Reichert, D. Scarfe, T. H. Metzger, J. Peisl, J. Bai, and S. C. Moss PRL **81**, 2276 (1998).

[13] R. A. Cowley, Phys.Script. **T66**, 24 (1996).

[14]T. W. Ryan, R. J. Nelmes, R. A. Cowley, and A. Gibaud, PRL **56**, 2707 (1986).

[15] D.F. Mc Morrow, N. Hamaya, S. Shimomura, Y. Fuji, S. Kishimoto, H. Iwasaki, Solid State Comm. 76, 443 (1990).

[16] D. B. Marshall, A. G. Evans, B. T. K. Yakub, J. W. Tien, and G. S. Kino, Proc. Roy. Soc. A **385**, 461 (1983).

[17] D. B. Marshall, B. R. Lawn, and P. Chantikul, J. Mater. Sci. **14**, 2225 (1979).

[18] B. Jaffe, W. R. Cook Jr., H. Jaffe, Piezoelectric Ceramics, Academic Press, London NY (1971).

[19] M. Otonicar, J. Park, M. Logar, G. Esteves, J.L. Jones , B. Jancar, Acta Materialia **127** 319 (2017) ,

[20] X. Liu, S. Xue, F. Wang, J. Zhai, B. Shen, Acta Materialia **164** 12 (2019).

[21] A. Bencan, E. Oveisi, S. Hashemizadeh, V. K. Veerapandiyan, T. Hoshina, T. Rojac, M. Deluca, G. Drazic, D. Damjanovic, Nat. Commun. **12**, 3509 (2021).

[22] A. Pramanick, D. Damjanovic, J. E. Daniels, J. C. Nino, and J. L. Jones, J. Am. Ceram. Soc. **94**, 293 (2011).

[23] D. Damjanovic, J. Appl. Phys. **82**, 1788 (1997).

[24] X. Meng, X. Wen, and G. Qin, Comput. Mat. Sci. **49**, S372 (2010).

[25] G. Xu, Z. Zhong, Y. Bing, Z.-G. Ye, C. Stock and G. Shirane, Phys. Rev. B **67**, 104102 (2003).

[26]S. Stich, K. Ding, Q. K. Muhammad, L. Porz, C. Minnert, W. Rheinheimer, K. Durst, J. Rödel, T. Frömling, X. Fang J Am. Ceram. Soc. **105**, 1318 (2022).

# Methods

## ***Synthesis***

Disc-shaped (10-12 mm diameter and ~ 0.5-0.8 mm thickness) dense PZT, $BaTiO3$, and other piezoceramics investigated in this work were synthesized by the conventional solid-state sintering method. The density of the discs was ~ 95 % of the theoretical density.

**Surface grinding:** Sintered specimens of different ferroelectric, relaxor ferroelectric compositions were hand-ground using emery papers of different grit sizes [from 200 (coarse-grain emery paper) to 1000 (fine-grit)] for 5 minutes. In addition, some samples were polished with 400-grit sandpaper for varying durations. However, the surface morphology remained similar whether polished for 5, 10, or 20 minutes. Grinding for more time simply detaches more grain from the pellet, making it thinner. The results were found to be reproducible. Unless otherwise specified, all experiments were carried out on sintered ceramic piezoceramic discs that were hand-ground with 400-grit sandpaper for approximately 5 minutes. No liquid was used during the manual grinding process.

**Thermal annealing:** Thermal annealing experiments on the surface-ground discs were performed by heating the discs at various annealing temperatures for 1 hour in furnaces operating under ambient conditions.

**Electrical measurements:** Silver electrodes were applied to both surfaces of each disc-shaped sample at room temperature. The electric field was applied through the thickness of the specimen, ensuring that the surface normal was parallel to the field. Electrical measurements were performed on polished pellets with thicknesses below 200 μm. The observed changes can therefore be directly attributed to the contribution of the stressed surface layer. Furthermore, by repeating the measurements after annealing—which relieves the surface stress—we confirmed that the functional changes disappeared, verifying their origin in the stressed region.

## ***X-ray diffraction with Lab XRD***

X-ray diffraction (XRD) measurements were performed using a 9-kW rotating anode Rigaku (Model: Smart Lab) diffractometer machine with Johanson monochromator in the incident beam to remove the Cu-K$\alpha_2$ radiation. Diffraction data was collected in the reflection geometry.

### ***Estimation of domain switching fraction and lattice strain***

The switched fraction of the tetragonal ferroelectric-ferroelastic domains by the compressive biaxial residual surface stress was determined using the relation [1]

$$\eta_{002,T} = \frac{\frac{I_{002}}{I'_{002}}}{\frac{I_{002}}{I'_{002}} + 2\frac{I_{200}}{I'_{200}}} - \frac{1}{3}$$

The primed and the unprimed quantities are intensity of the 002 and 200 Bragg peaks after and before the surface grinding.

### **Depth Scan of domain switching and lattice parameters using high energy synchrotron x-rays**

In situ X-ray diffraction data were collected at beamline ID15A [2] of the European Synchrotron Radiation Facility (ESRF-EBS [3]) using an X-ray energy of 85 keV (wavelength 0.1459 Å) selected by a liquid $N_2$-cooled Si (111) Laue-Laue monochromator.

The X-ray beam was slitted down to a horizontal size of 150 µm and focused vertically to a size of 1 µm by means of a bent Kirkpatrick-Baez (KB) mirror. In all cases, the beam plane is aligned with the sample surface plane prior to scanning.

Matchstick-shaped sample (length :10 mm, breadth: 2 mm, thickness: 0.2 mm) of PZT52 was mounted in a Critus transmission-geometry cell [4]. The top sample surface was aligned to within 0.15° of the direction parallel to the beam through a tilt stage mounted underneath the electric field cell. After alignment, samples were scanned vertically across the beam in a range comprising both the top and bottom surfaces.

Scattered X-rays were detected by a Dectris Pilatus3 X 2M CdTe placed at 1000 mm from the sample and approximately perpendicular to the X-ray beam. Optimal powder averaging was ensured by collecting over a 10° sweep of the sample around the (tilted) vertical axis. Detector images were integrated [5] into 7 azimuthal sectors representing the different orientations of the scattering vector with respect to the surface normal (see below).

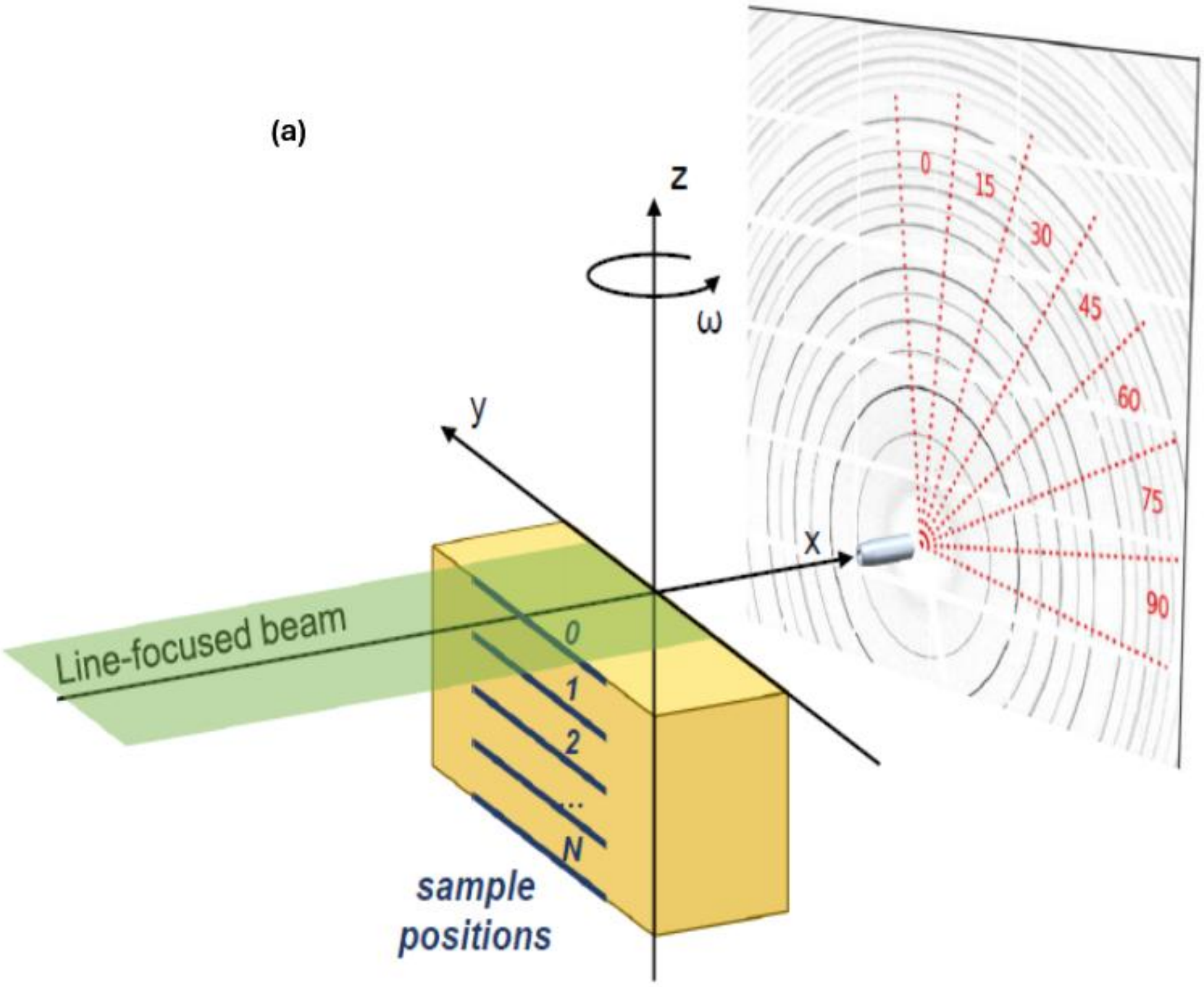

Schematic of the depth scan high-energy transmission diffraction measurement at ESRF.

## Calculation of elastic constants of tetragonal $BaTiO_3$ and $PbZr_{0.5}Ti_{0.5}O_3$ using Density Functional Theory

All spin-polarized ground state total energies were calculated using density functional theory in the Viena ab initio simulation package [6,7], with the frozen core electrons represented by the projector augmented wave [8, 9] potentials. In this work, we use the Hubbard $U$−corrected strongly constrained and appropriately normed [10] exchange-correlation functional, with $U$ value of 2.5 for Ti, as obtained from our prior work [11]. A plane-wave kinetic energy cutoff of 520 eV was employed, and the Fermi surface integration was performed using Gaussian smearing with a width of 0.05 eV. Reciprocal space sampling utilized a Γ-centered

Monkhorst−Pack *k*-point mesh with a density of at least 48 points per $Å^{-1}$. Ground-state structural relaxation convergence criteria were set such that the total energy and atomic forces were below $10^{-5}$ eV and |0.03| eV/Å, respectively. The starting structure of tetragonal $BaTiO_3$ (with space group of *P4mm*) and $PbTiO_3$ (*P4mm*) were obtained from the inorganic crystal structure database (ICSD). A $2 \times 2 \times 2$ supercell (containing 40 atoms) of the $PbTiO_3$ unit cell was used to generate the $PbZr_{0.5}Ti_{0.5}O_3$ compositions by substituting Zr and Ti atoms in a 1:1 ratio at Ti sites. All possible Zr-Ti orderings were enumerated (10 configurations) using the pymatgen package [12], and the configuration with the lowest energy was considered the ground-state structure, as shown in Fig. S14. For each strained configuration, we calculated the total energy without relaxing the shape of the cell, ionic positions or cell volume. We calculated the bulk and Young’s modulus of the perovskites considered (Table S1) using their respective analytical relationships with the calculated elastic constants [13].

## Calculation of Residual Stress

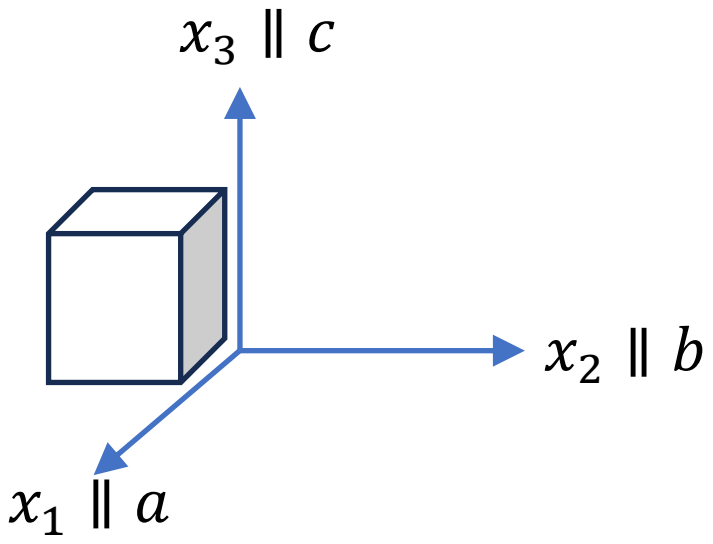

Assuming the shear components to be negligible, the stress ( σ) and strain (ε) components (in the given coordinate system see Fig on the left) for a tetragonal crystal are related as:

$$\sigma_1 = c_{11}\varepsilon_1 + c_{12}\varepsilon_2 + c_{13}\varepsilon_3 \ldots.. (a)$$

$$\sigma_2 = c_{12}\varepsilon_1 + c_{22}\varepsilon_2 + c_{13}\varepsilon_3 \ldots\ldots (b)$$

$$\sigma_3 = c_{13}\varepsilon_1 + c_{13}\varepsilon_2 + c_{33}\varepsilon_3 \ldots\ldots (c)$$

Since the problem is **radially symmetrical:**

$$\varepsilon_1 = \varepsilon_2$$

and

$$\sigma_1 = \sigma_2$$

Also, the stress state is **biaxial with free expansion along the c-axis**:

$$\sigma_3 = 0$$

From equation (c):

$$0 = 2c_{13}\varepsilon_1 + c_{33}\varepsilon_3$$

$$\Rightarrow \varepsilon_1 = -\frac{c_{33}}{2c_{13}}\varepsilon_3$$

Substituting into the expression for $\sigma_1$(or $\sigma_2$):

$$\sigma_1 = \sigma_2 = (c_{11} + c_{12})\varepsilon_1 + c_{13}\varepsilon_3$$

$$= -(c_{11} + c_{12})\frac{c_{33}}{2c_{13}}\varepsilon_3 + c_{13}\varepsilon_3$$

$$= -\left(\frac{(c_{11} + c_{12})c_{33}}{2c_{13}} - c_{13}\right)\varepsilon_3$$

## Method Reference

[1] A. Pramanick, D. Damjanvic, J. E. Daniels, J. C. Nino, and J. L. Jones, Origins of electromechanical coupling in polycrystalline ferroelectrics during subcoercive electric loading, J. Am. Ceram. Soc.**94**, 293 (2011).

[2] G. B. Vaughan, R. Baker, R. Barret, J. Bonnefoy, T. Buslaps, S. Checchia, D. Duran, F. Fihman, P. Got, and J. Kieffer, ID15A at the ESRF–a beamline for high speed operando X-ray diffraction, diffraction tomography and total scattering, J. Synchrotron Radiat. **27**, 515 (2020).

[3] P. Raimondi, et. al., The extremely brilliant source storage ring of the european synchrotron radiation facility, Communications Physics **6**, 82 (2023).

[5] G. Ashiotis, A. Deschildre, Z. Nawaz, J. P. Wright, D. Karkoulis, F. E. Picca, and J. Kieffer, J. Appl. Cryst **48**, 510 (2015).

[6] G. Kresse and J. Furthmüller, Phys. Rev. B **54**, 11169 (1996)

[7] G. Krasee and H. Hafner, Phys. Rev. B **47**, 558(R) (1993)

[8] G. Kresse and D. Joubert, Phys. Rev. B **59**, 1758 (1999);

[9] P. E. Blochl, Phys. Rev. B. **50**, 17953 (1994).

[10] Jianwei Sun, Adrienn Ruzsinszky, and John P. Perdew, Phys. Rev. Lett. **115**, 036402 (2015)

[11] O. Y. Long, G. S. Gautam, E. A. Carter, Phys. Rev. Mater. **4**, 045401 (2020).

[12] S. P. Ong, W. D. Richards, A. Jain, G. Hautier, M. Kocher, S. Cholia, D. Gunter, V. L. Chevrier, K. A. Persson, G. Ceder, Computational Materials Science **68,** 314 (2013).

[13] X. Meng, X. Wen, G. Qin, Computational Materials Science **49**, S372 (2010).

# Supplementary Information

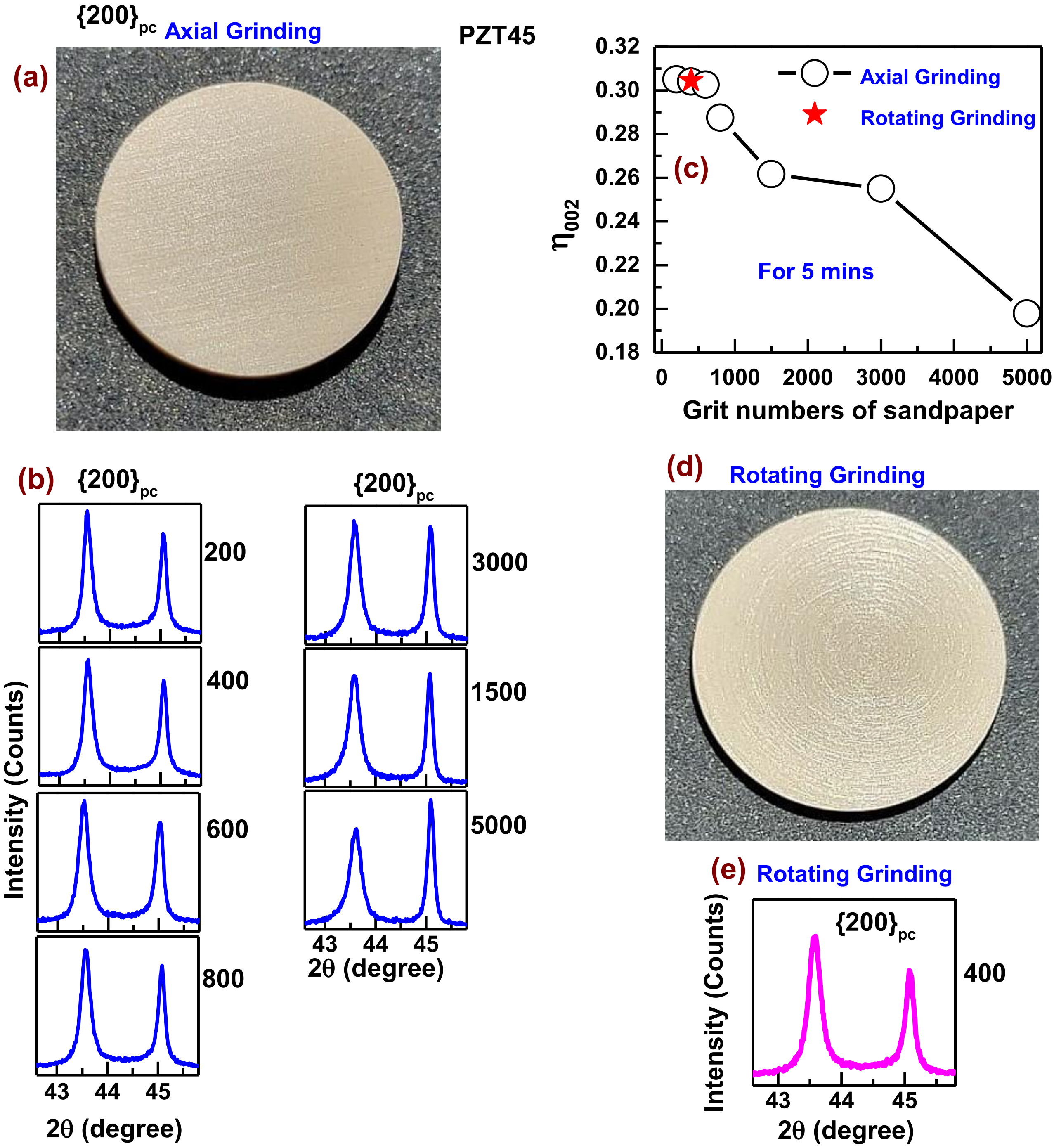

**Figure. S1:** (a) Disc-shaped sample of $PbZr_{0.45}Ti_{0.55}O_3$ (PZT45) with linear scratches produced using 400-grit sandpaper. (b) $\{200\}_{pc}$ Bragg peak of XRD patterns collected from surfaces scratched with different grit numbers. The relative intensity of the {200} peak pair changes with increasing grit number. (c) Domain reorientation fraction ($\eta_{002}$) as a function of grit number. The fraction remains nearly constant upto 600 grit. (d) Disc sample with circular

scratches produced using 400-grit sandpaper. (e) XRD pattern of the circularly scratched sample, which closely resembles that of the linearly scratched sample. The corresponding $\eta_{002}$ value is marked with a red star in (c). The two values are same confirming that domain the biaxial residual stress is not dependent on the manner we ground the surface.

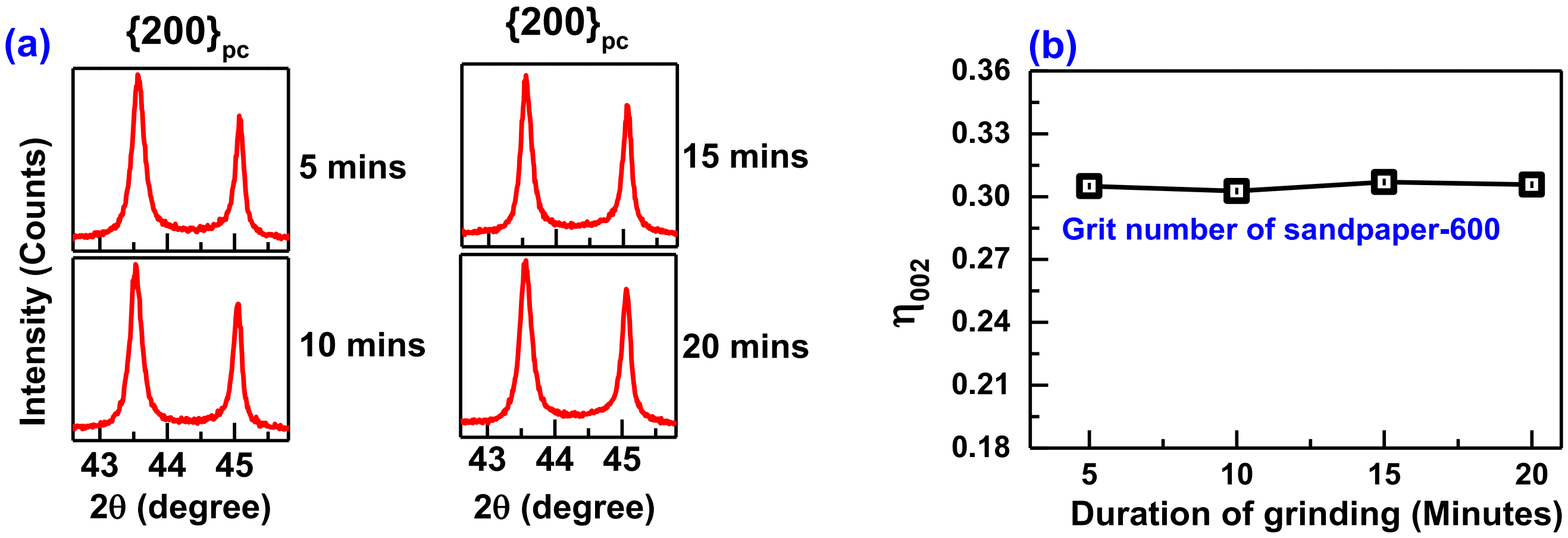

**Figure. S2:** (a) XRD patterns were collected from the ground surface of PZT45 after grinding for different durations. (b) Domain reorientation fraction ($\eta_{002}$) as a function of grinding duration. The results indicate that switching fraction is independent of grinding duration beyond 5 minutes.

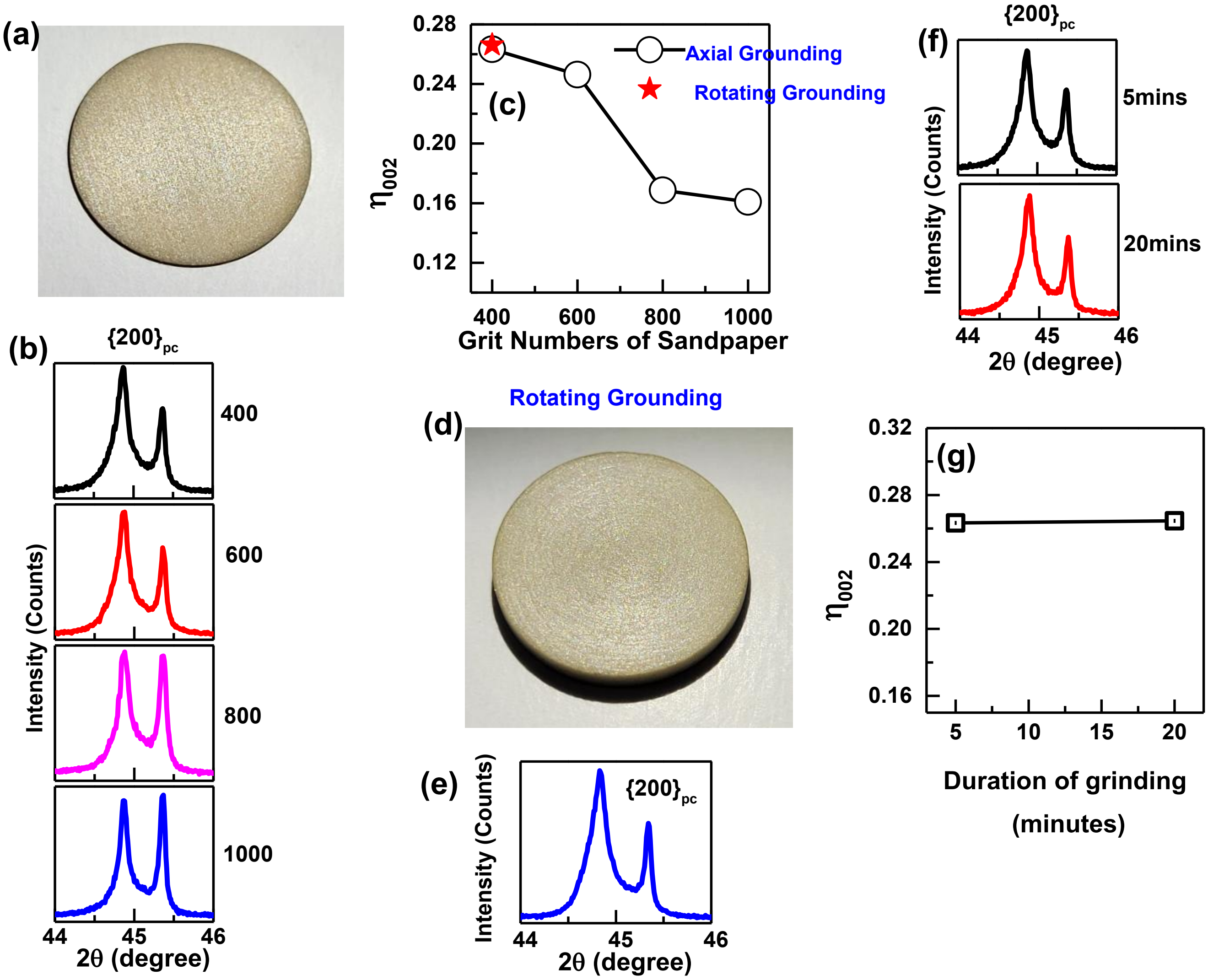

**Figure S3:** Surface grinding effects on $BaTiO_3$ (BT). (a) Disc-shaped BT sample with linear scratches introduced using 400-grit sandpaper. (b) $\{200\}_{pc}$ Bragg peaks from surfaces scratched with different grit numbers, showing systematic changes in the relative intensity of the {200} peak pair. (c) Domain reorientation fraction ($\eta_{002}$) as a function of grit number, remaining nearly constant below 600 grit. (d) BT sample with circular scratches produced using 400-grit sandpaper. (e) XRD pattern of the circularly ground surface, closely resembling that of the linearly ground surface; the corresponding $\eta_{002}$ value is marked with a red star in (c), confirming that domain reorientation (residual stress) is independent of grinding direction. (f) XRD patterns from samples polished with 400-grit sandpaper for varying grinding durations. (g) $\eta_{002}$ as a function of polishing duration, demonstrating that surface texture is also independent of grinding duration.

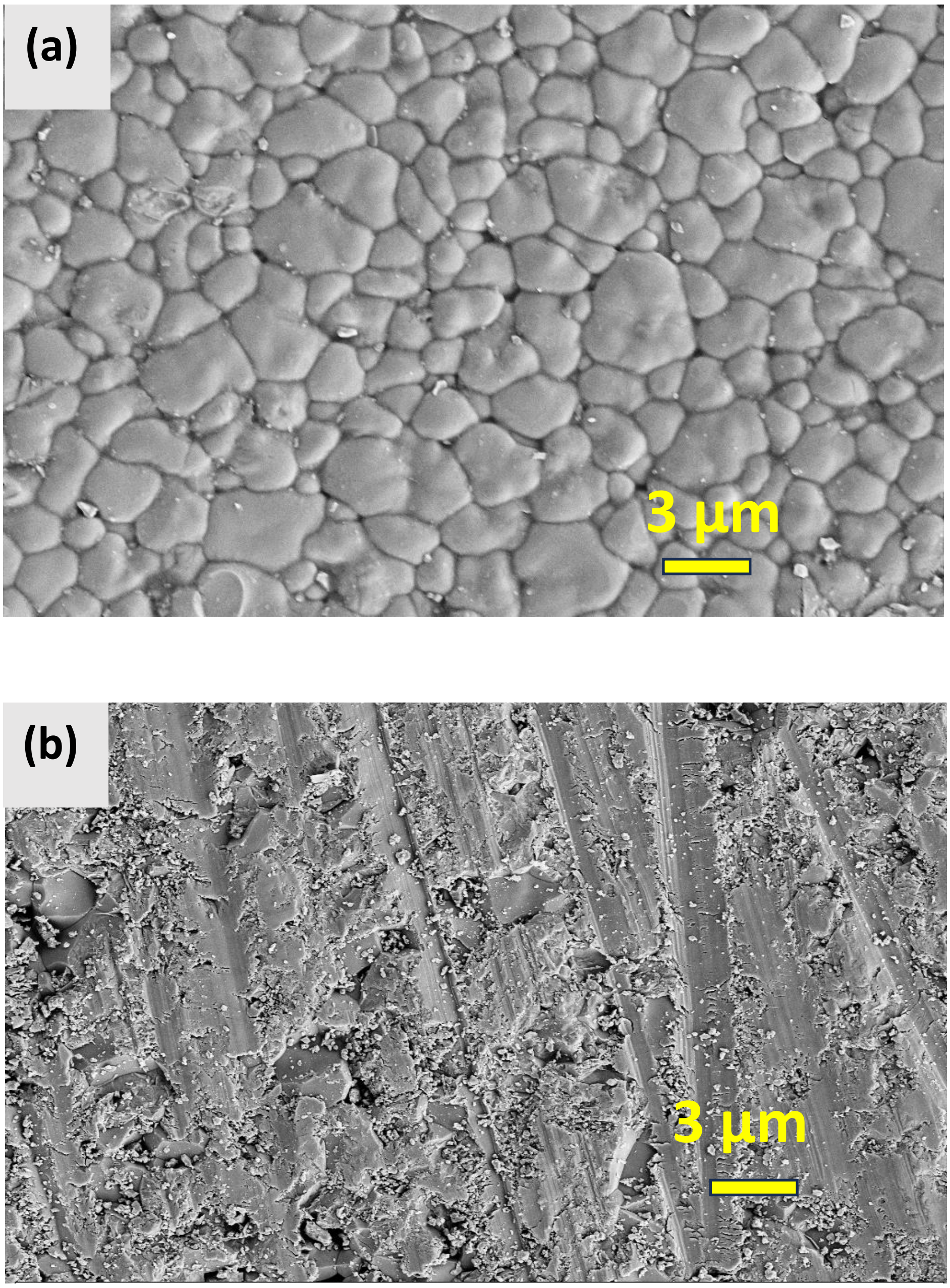

**Figure S4:** SEM images of unground (a) and ground (b) surfaces of PZT45.

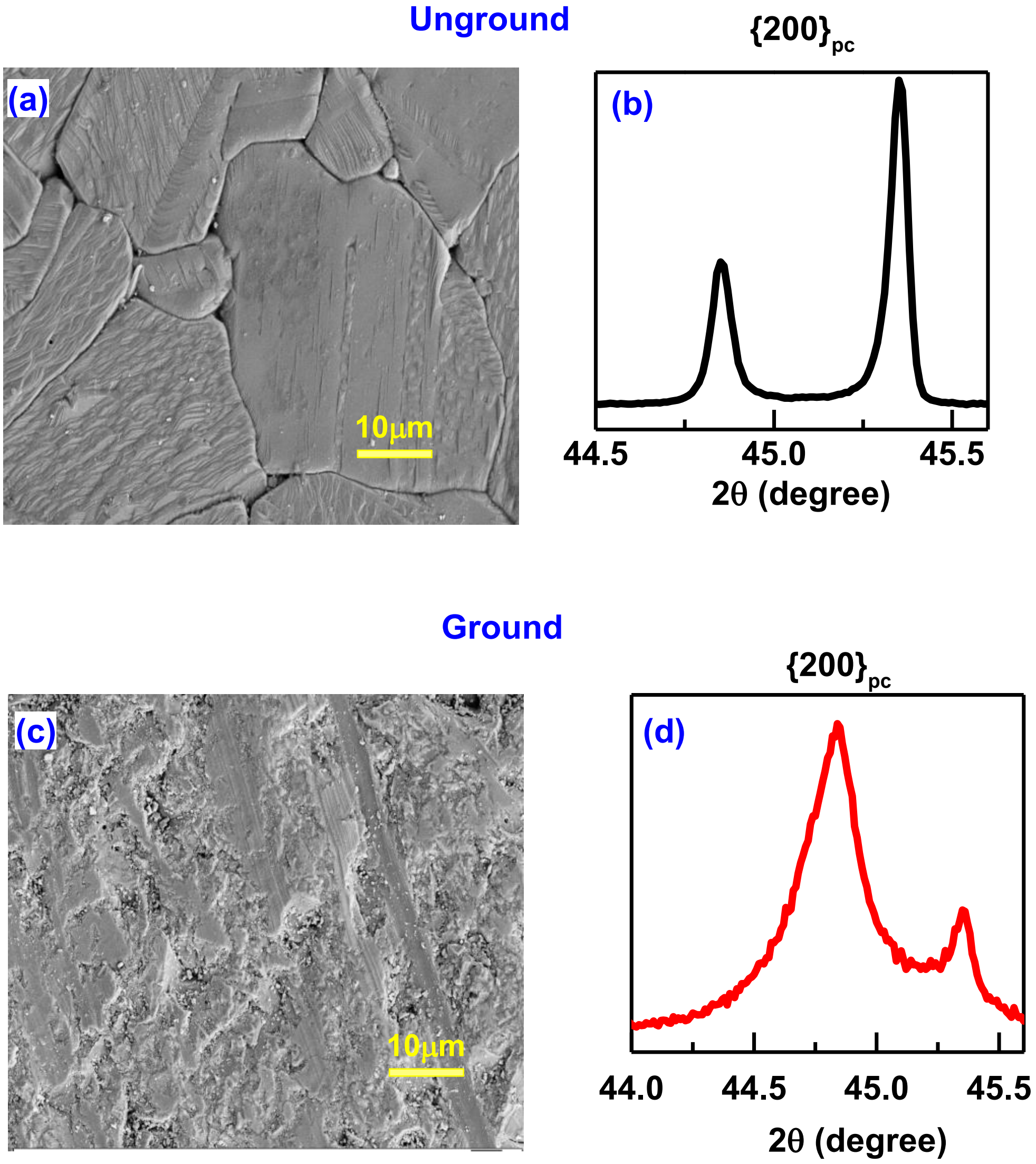

**Figure S5**: (a, c) Scanning electron microscopy (SEM) images and (b, d) corresponding X-ray diffraction (XRD) patterns of the unground and ground surfaces of $BaTiO_3$ piezoceramic. After grinding with 400-grit emery paper, the grain structure is no longer visible, leading to the preferential orientation of *c*-domains at the expense of reduced *a/b*-domains.

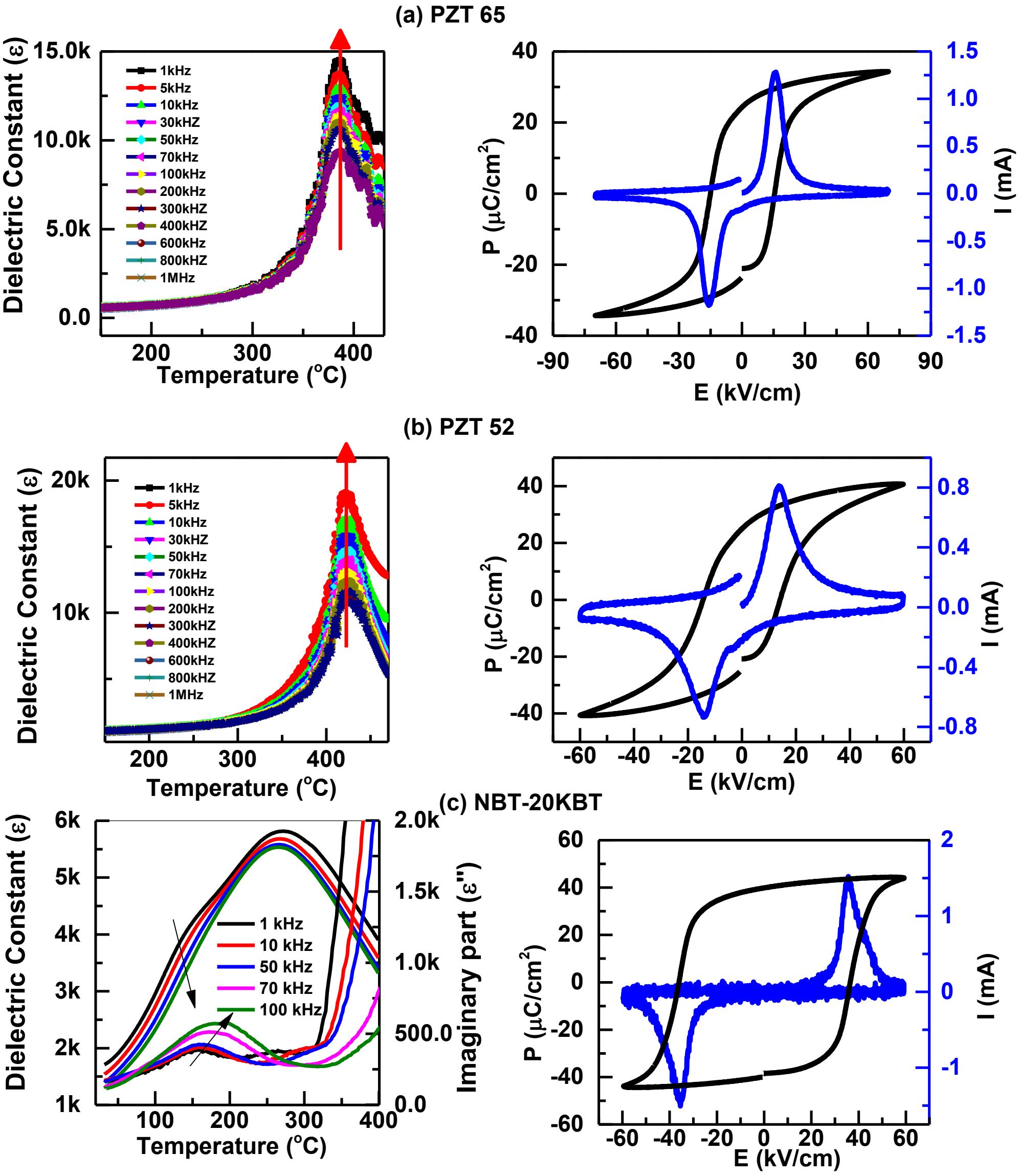

**Figure S6:** Dielectric and ferroelectric properties of (a) PZT65, (b) PZT52, and (c) NBT-20KBT.

For PZT65 and PZT52, the high-temperature dielectric constant measured at different frequencies exhibits a well-defined transition temperature with a sharp peak, without significant frequency dispersion. Additionally, both compositions display square-shaped polarization-electric field (P–E) loops with clear remnant polarization, confirming their behavior as normal ferroelectrics. In contrast, NBT-20KBT shows a broad, diffuse maximum in the dielectric constant over a wider temperature range, with both the real and imaginary components exhibiting strong frequency dependence below the temperature of maximum permittivity. This behaviour is characteristic of a relaxor ferroelectric. However, under an applied electric field, NBT-20KBT exhibits a square-shaped P–E loop with clear remnant polarization, indicative of normal ferroelectric behavior. Furthermore, the current-electric field (I–E) curve reveals two sharp peaks during electric field loading, suggesting that NBT-20KBT behaves as a non-ergodic relaxor in its virgin state and transforms into a normal ferroelectric upon poling [1-3].

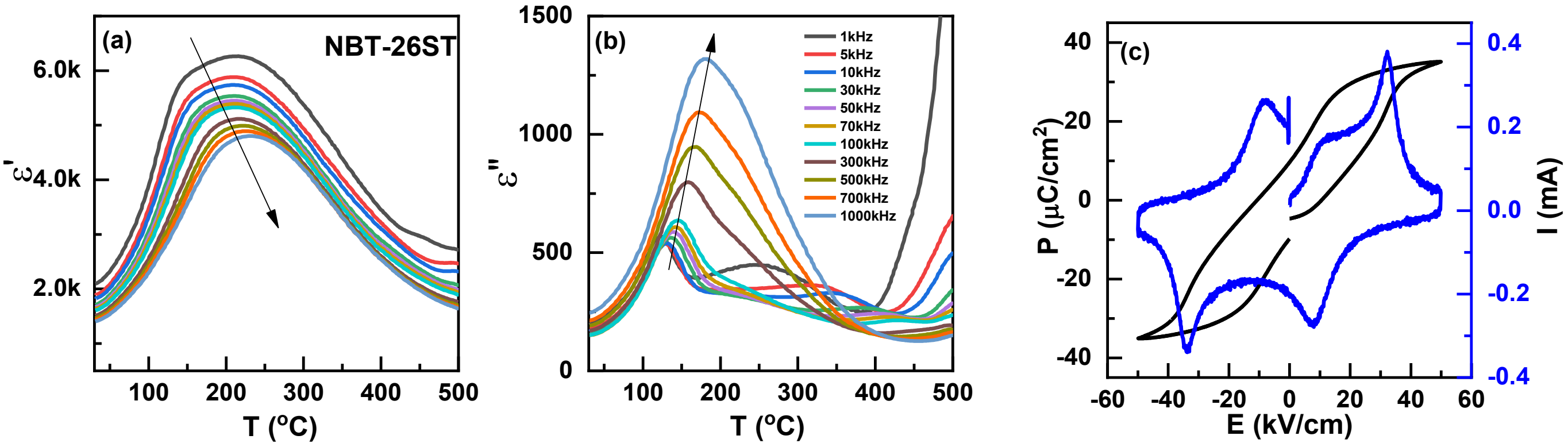

**Figure S7:** Dielectric and ferroelectric properties of $Na_{0.5}Bi_{0.5}TiO_3$–$0.26SrTiO_3$ (NBT-26ST), confirming its ergodic relaxor behavior.

(a,b) Temperature and frequency dependence of the real ($\varepsilon'$) and imaginary ($\varepsilon''$) parts of the dielectric permittivity, revealing the presence of dynamic polar nanoregions (PNRs) and the absence of a sharp phase transition, indicative of relaxor behavior. (c) Polarization–electric field (P–E) and current–electric field (I–E) loops. The slim P–E loop with negligible remanent polarization and a low coercive field suggests fully reversible polarization switching. The I–E curve of NBT-26ST exhibits four characteristic peaks, a typical feature of NBT-based ergodic relaxors [4-7]. It confirms that the composition belongs to ergodic relaxor category, consistent with previous studies [8, 9]. However, the measured weak-field piezoelectric coefficient (d33) of NBT-26ST is not entirely zero (~20 pC/N), suggesting that the composition is not a pure ergodic relaxor but rather a mixture of a major ergodic relaxor state with a very minor nonergodic/ferroelectric relaxor state.

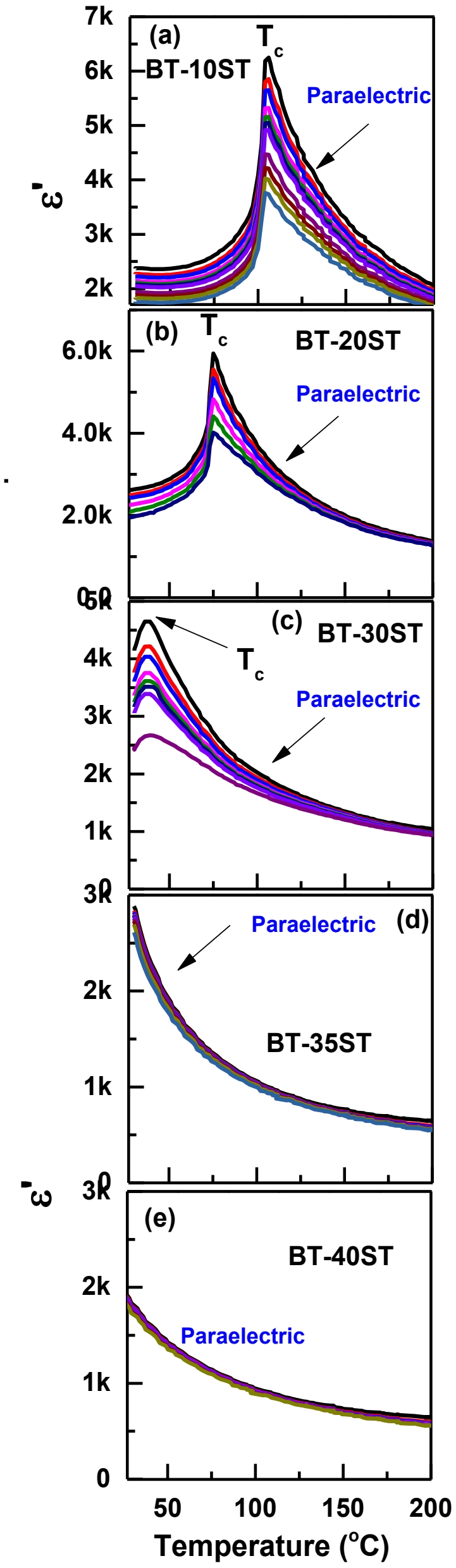

**Figure S8:** High-temperature dielectric response and structural evolution of $BaTiO_3$-$SrTiO_3$ (BT-ST) solid solutions, confirming the paraelectric state of BT-40ST at room temperature.

**(a–e)** Temperature-dependent dielectric constant measured at different frequencies for representative compositions: BT-10ST, BT-20ST, BT-30ST, BT-35ST, and BT-40ST. The second column presents the corresponding $\{200\}_{pc}$ Bragg profiles from X-ray diffraction (XRD) at room temperature. The data indicate that the ferroelectric tetragonal phase persists up to BT-30ST. Consistent with previous studies [10], BT-10ST exhibits a well-defined Curie temperature ($T_c$ ~105 °C) characterized by a sharp, frequency-independent dielectric peak, indicative of a normal ferroelectric-to-paraelectric transition. With increasing $SrTiO_3$ content, $T_c$ systematically decreases, falling below room temperature for BT-35ST, which exhibits a paraelectric state at ambient conditions. In studied composition BT-40ST, the absence of peak splitting in the $\{200\}_{pC}$ Bragg profile further confirms its paraelectric structural state.

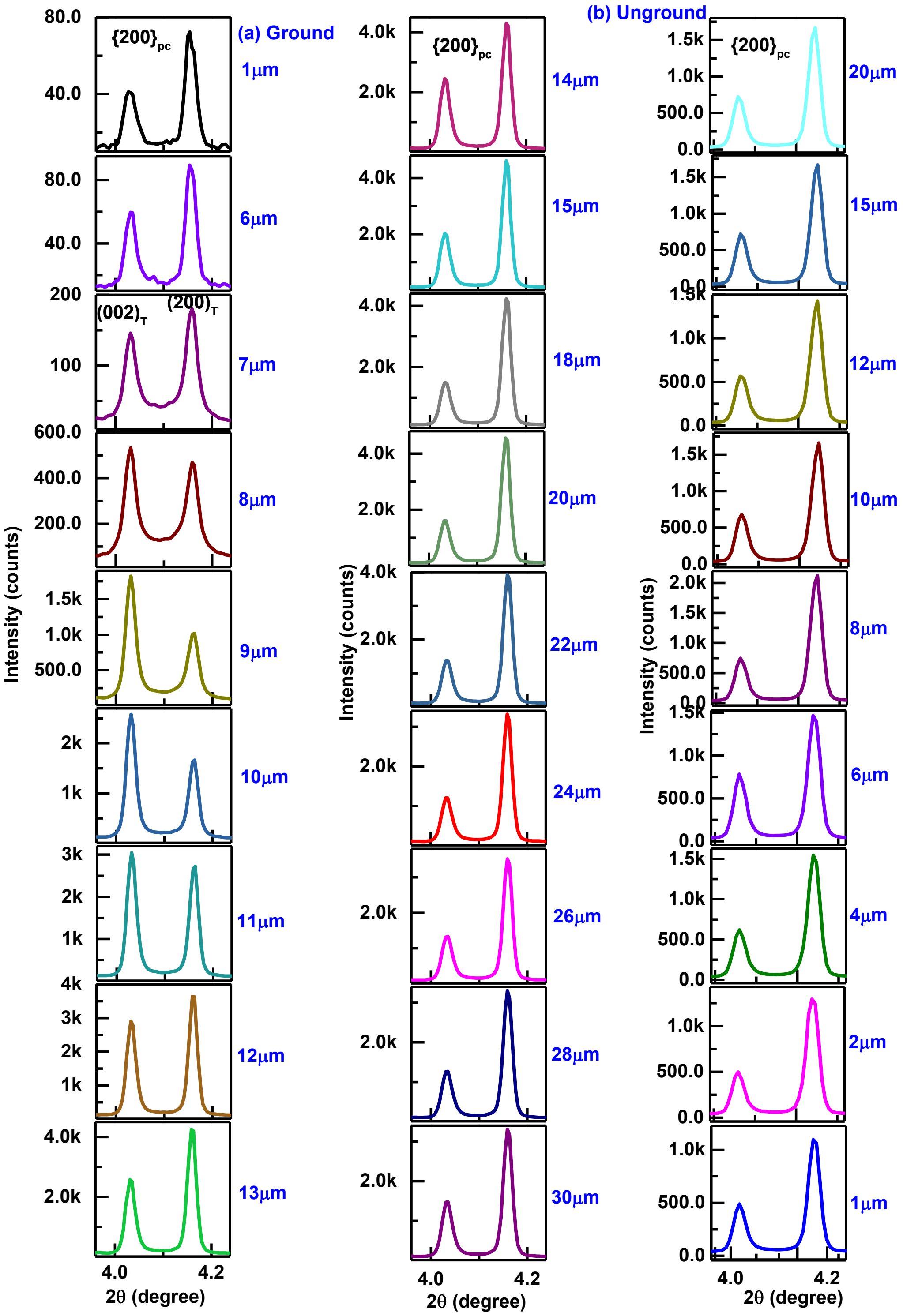

**Figure S9:** Evolution of the $\{200\}_{pc}$ X-ray Bragg profile as a function of depth in (a) ground and (b) unground PZT45.

Evolution of the $\{200\}_{pc}$ X-ray Bragg profile at an angle of 0° between the surface normal and the $q$-vector (as shown in Fig. S9) as a function of depth from the surface to the centre of ground

PZT45. No significant changes are observed in the diffraction pattern, and the $\{200\}_{pc}$ peak remains untextured up to a depth of ~6 µm. Beyond this depth, the intensity of the $(002)_T$ peak increases, with maximum texturing—where the intensity of the $(002)_T$ peak exceeds that of the $(200)_T$ peak—occurring at ~9–10 µm. This indicates that residual stress is maximized at this depth. Above 10 µm, the degree of texturing decreases, and relative changes in the $\{200\}_{pc}$ peak pair become negligible beyond 20 µm, suggesting that the effects of grinding extend to approximately 20 µm from the surface. We did not find any noticeable change in the diffraction pattern with varying depth for the unground specimen.

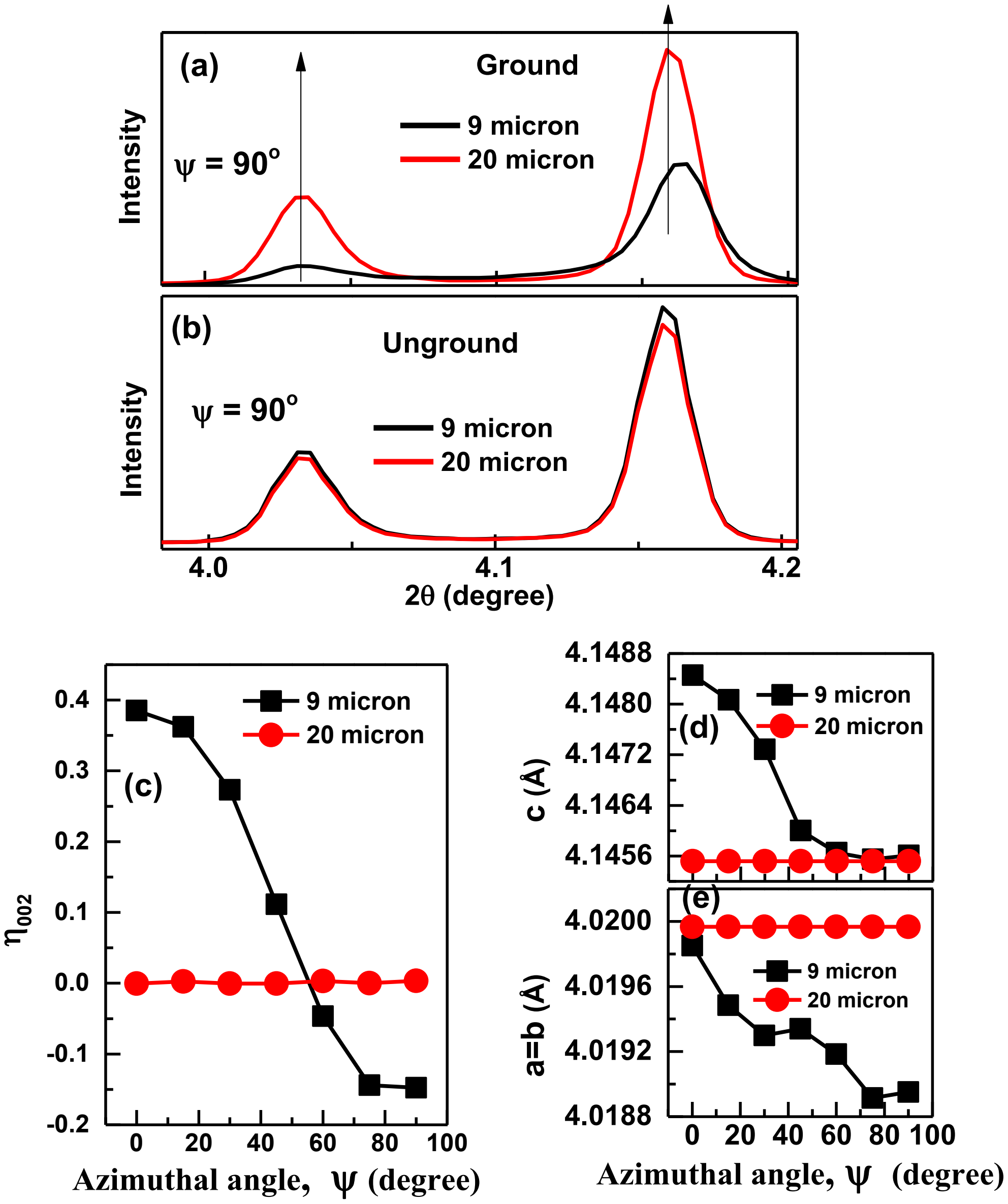

**Figure S10:** (a, b) shows the pseudocubic $\{200\}_{pc}$ Bragg profile obtained from diffraction from a depth of 9 microns and 20 microns of ground (a) and surface-unground (b) PZT45 at Azimuthal Angle $\Psi = 90^0$. (c-e) shows the azimuthal angle dependence of the switching fraction of tetragonal ferroelastic domains (c), c-lattice parameter (d) and a=b- lattice parameters (e) for 9 micron and 20-micron depth of the ground specimen.

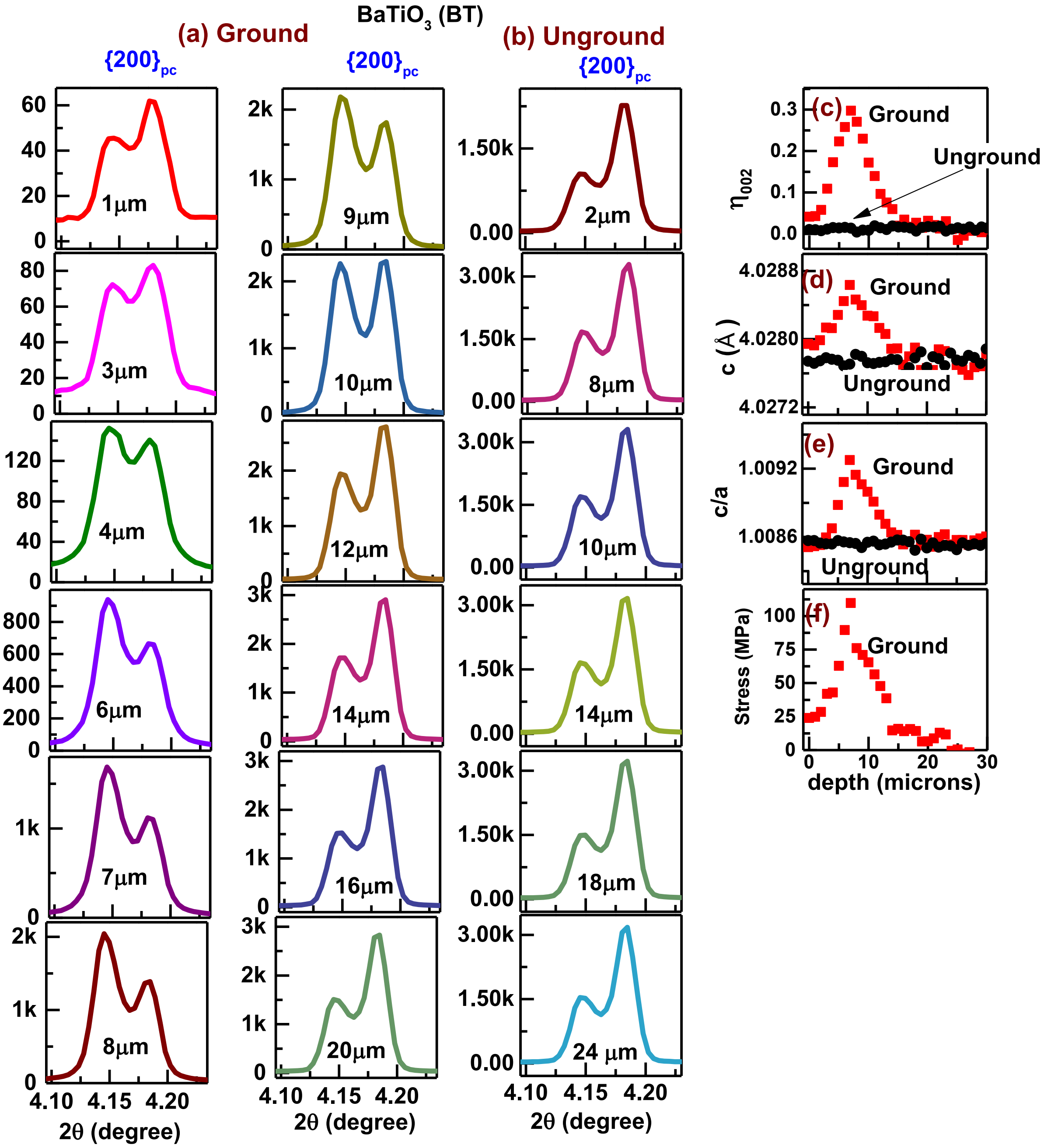

**Figure S11:** Evolution of the $\{200\}_{pc}$ X-ray Bragg profile as a function of depth in (a) ground and (b) unground $BaTiO_3$(BT).

Evolution of the $\{200\}_p$ X-ray Bragg profile at an angle of 0° between the surface normal and the *q*-vector (as shown in Fig. S9) as a function of depth from the surface to the centre of ground BT. No significant changes are observed in the diffraction pattern, and the $\{200\}_{pc}$ peak remains untextured up to a depth of ~3 µm. Beyond this depth, the intensity of the $(002)_T$ peak increases, with maximum texturing—where the intensity of the $(002)_T$ peak exceeds that of the $(200)_T$ peak—occurring at ~6–8 µm. This indicates that residual stress is maximized at this depth. Above 7 µm, the degree of texturing decreases, and relative changes in the $\{200\}_{pc}$ peak pair become negligible beyond 18 µm, suggesting that the effects of grinding extend to approximately 18 µm from the surface. We did not find any noticeable change in the diffraction pattern with varying depth for the unground specimen. (c-f) depth dependence of the tetragonal domain switching fraction (c), tetragonal c-parameter (d), tetragonality (e), residual stress (f), of a surface ground sample.

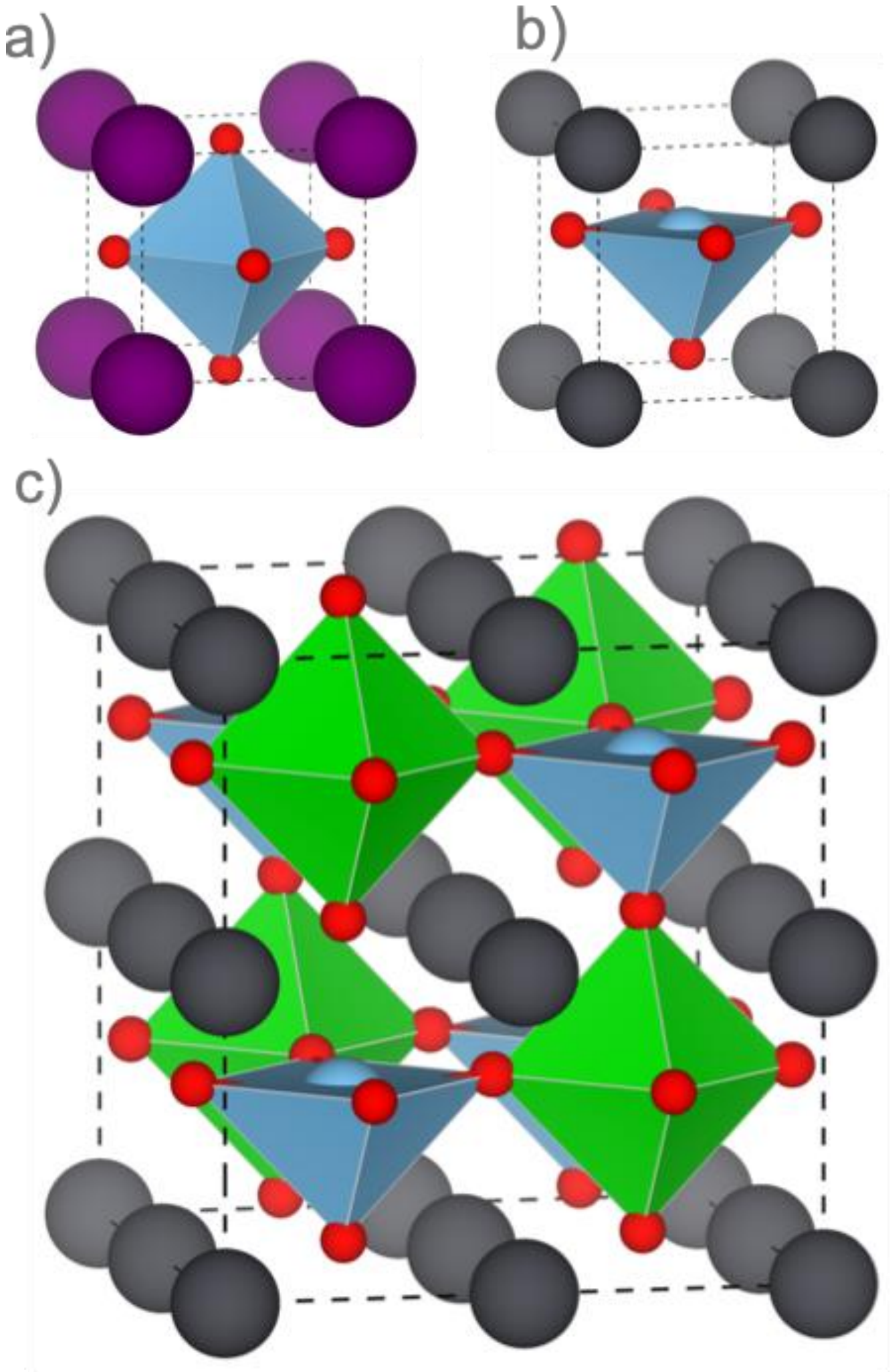

**Figure S12**: The crystal structure of of (a) $BaTiO_3$, of (b) $PbTiO_3$, (c) $PbZr_{0.5}Ti_{0.5}O_3$. Ba, Pb, Zr, Ti, and O are indicated by a purple, black, green, light blue and red spheres. The dashed line represents the size of the cell.

The geometrically relaxed crystal structure of $BaTiO_3$, and $PbZr_{0.5}Ti_{0.5}O_3$ are depicted in Figure S1 In $PbZr_{0.5}Ti_{0.5}O_3$, the Zr and Ti atoms are arranged in diagonally adjacent positions within the lattice, representing an optimized configuration that minimizes the system's total energy. For each of the six deformation types, the polynomial fit of the change in calculated total energy ($\Delta E$) versus strain for $BaTiO_3$, and $PbZr_{0.5}Ti_{0.5}O_3$ is depicted in Figure S2 and S3, respectively. The calculated elastic constant, bulk modulus, and Young’s modulus are presented in Table S1, alongside previously calculated values using the SCAN functional and experimentally measured values for $BaTiO_3$ [11].

Notably our SCAN+*U* calculated elastic of $BaTiO_3$ for $c_{11}$, $c_{44}$ and $c_{12}$ is in good agreement with previously calculated elastic constants using SCAN functionals. For $BaTiO_3$, our calculated values for $c_{66}$, $c_{12}$, and $c_{13}$ also show good agreement with the experimental data. However, the calculated values for $c_{11}$, $c_{33}$ and $c_{44}$ tend to overestimate the experimental values. This discrepancy is likely due to the varying temperature dependence of a particular elastic constants compared to others, as the DFT calculations do not account for temperature effects [11]. Paul et al. observed similar trends for the elastic constants $c_{11}$ and $c_{44}$ in $BaTiO_3$ and $PbTiO_3$ based on their SCAN calculations. [11] Additionally, the calculated elastic constants for $PbZr_{0.5}Ti_{0.5}O_3$ are comparable to those of $BaTiO_3$, with the exception of $c_{44}$ and $c_{66}$ , where $PbZr_{0.5}Ti_{0.5}O_3$ exhibits lower values. Subsequently, our calculated values for the bulk modulus and Young’s modulus for both $BaTiO_3$ and $PbZr_{0.5}Ti_{0.5}O_3$ are comparable, with $PbZr_{0.5}Ti_{0.5}O_3$ showing slightly lower values.

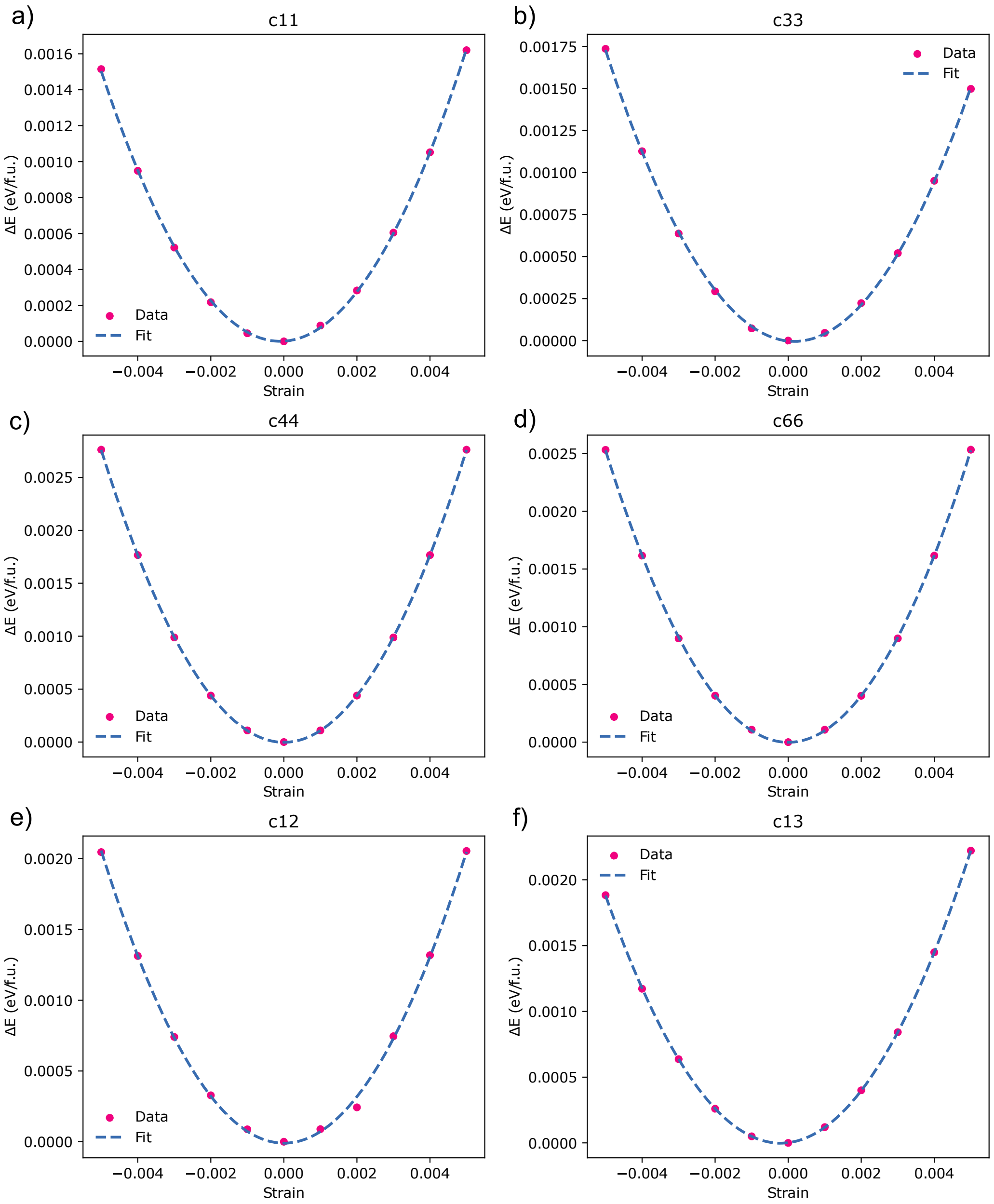

**Figure S13**: The calculated change in energy ($\Delta E$) versus strain for $BaTIO_3$ used to determine each of the six elastic constants: $c_{11}$(a) $c_{33}$(b), $c_{44}$(c), $c_{66}$(d), $c_{12}$(e), and $c_{13}$ (f). The magenta solid circle represent

the calculated data at a given strain and the dashed blue parabola represents the polynomial fit to the calculated data.

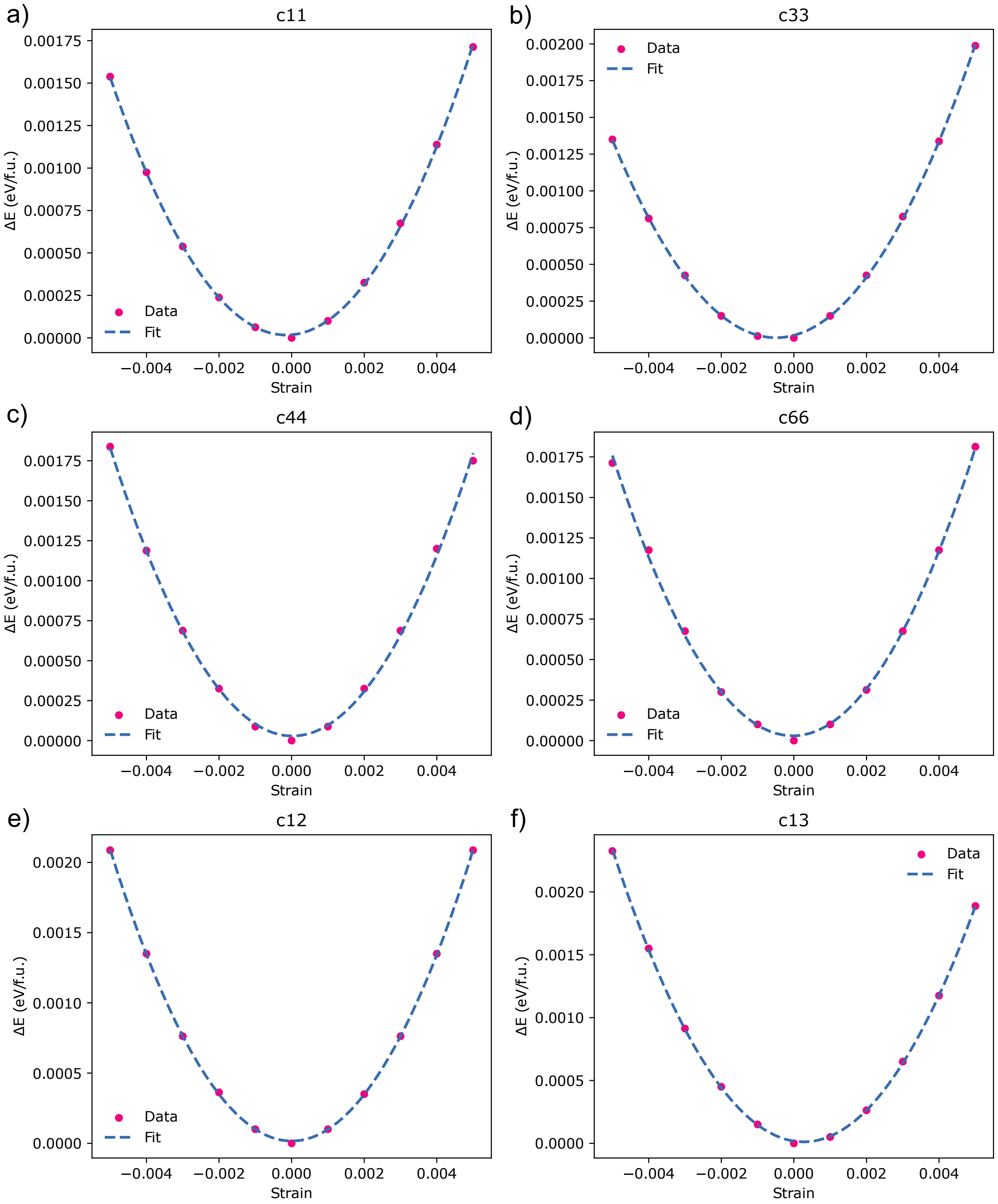

**Figure S14:** The calculated change in energy ($\Delta E$) versus strain for $PbZr_{0.5}Ti_{0.5}O_3$ used to determine each of the six elastic constants: $c_{11}$(a) $c_{33}$(b), $c_{44}$(c), $c_{66}$(d), $c_{12}$(e), and $c_{13}$ (f).

**Table S1**: The SCAN+*U* calculated elastic constants, bulk modulus and Young’s modulus ($10^{11}$ N/m$^2$) for tetragonal $BaTiO_3$ and $PbZr_{0.5}Ti_{0.5}O_3$ crystals. B represents Bulk modulus, and $B_a$, $B_b$, and $B_c$ represents Youngs modulus along a-axis, b-axis, and c-axis, respectively.

| | **Elastic Constants in $10^{11}$ N/m$^2$** | | | |
|---|---|---|---|---|
| | **$BaTiO_3$** | | | **$PbZr_{0.5}Ti_{0.5}O_3$** |
| Parameters | This work (SCAN+*U*) | SCAN[11] | Exp[12] | This work (SCAN+*U*) |
| c11 | 3.08 | 3.28 | 2.11 | 3.04 |
| c33 | 3.19 | -- | 1.60 | 3.12 |
| c44 | 1.36 | 1.31 | 0.56 | 0.84 |
| c66 | 1.24 | -- | 1.27 | 0.83 |
| c12 | 1.05 | 1.18 | 1.07 | 1.01 |
| c13 | 1.12 | -- | 1.14 | 1.10 |
| | **Modulus in $10^{11}$ N/m$^2$** | | | |
| B | 1.75 | | | 1.72 |
| $B_a$ | 5.11 | | | 5.00 |
| $B_b$ | 5.11 | | | 5.00 |
| $B_c$ | 5.60 | | | 5.46 |

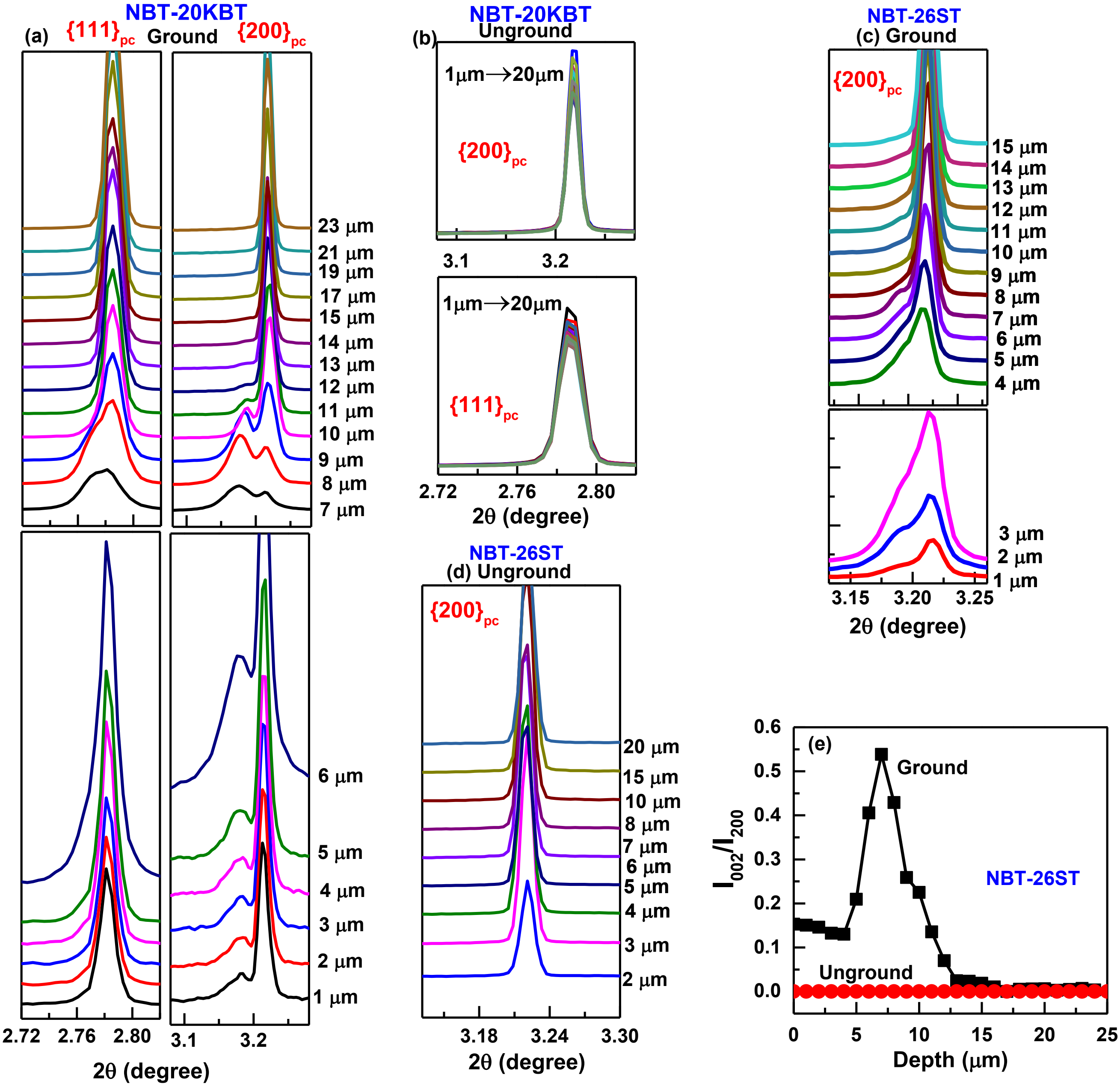

**Figure S15:** Evolution of the $\{111\}_{pc}$ and $\{200\}_{pc}$ X-ray Bragg profile as a function of depth in (a) ground and (b) unground NBT-20KBT. Similarly, depth dependent XRD patterns for (c) ground and (d) unground samples of NBT-26ST. (e) shows variation of relative intensity of (002) and (200) peaks as a function of depth for ground and unground samples, shown in Fig. (c, d).

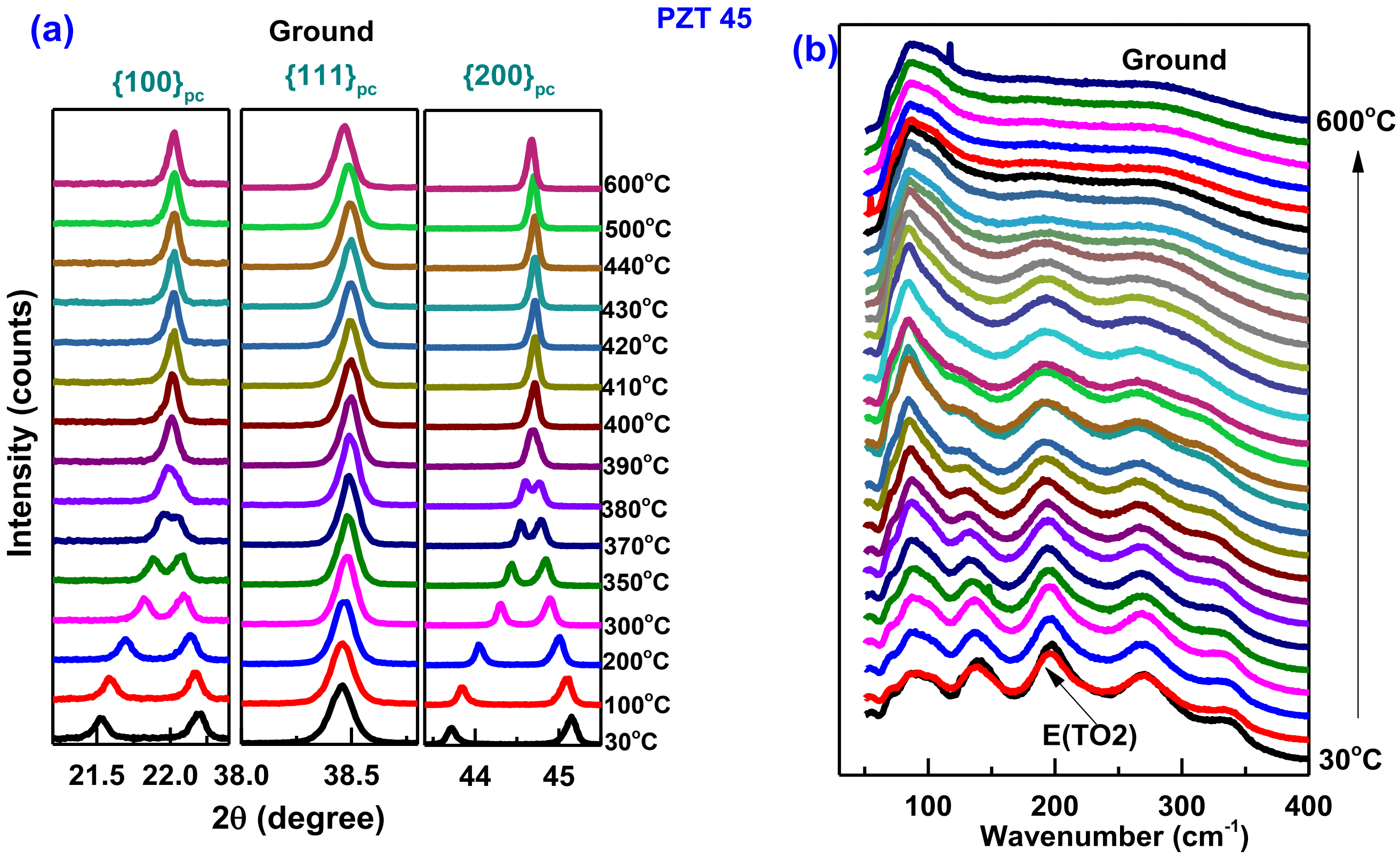

**Figure S16**: **(a)** Temperature evolution of three characteristic Bragg peaks, $\{100\}_{pc}$, $\{111\}_{pc}$, and $\{200_{pc}$, for annealed PZT45, illustrating structural transitions. At room temperature, the composition exhibits a tetragonal phase, as evidenced by the splitting of the {100} and {200} peaks, while the {111} peak remains a singlet. Upon heating, the peak splitting vanishes between 390°C and 400°C, coinciding with a sharp anomaly in the high-temperature dielectric constant at 395°C [Fig. 4a], which corresponds to the Curie temperature of unground PZT45. This suggests that the ferroelectric-paraelectric phase transition occurs at a lower temperature in annealed PZT45 compared to its ground counterpart. **(b)** The temperature-dependent Raman spectra of annealed PZT-45 capture the evolution of vibrational modes with increasing temperature. The frequency of the E(TO1) mode, corresponding to the ferroelectric phase, drops abruptly at 400 °C (Fig. 4d), suggesting sudden mode softening. This observation is consistent with the fact that the Curie temperature of annealed PZT-45 is close to 400 °C (Fig. 4a).

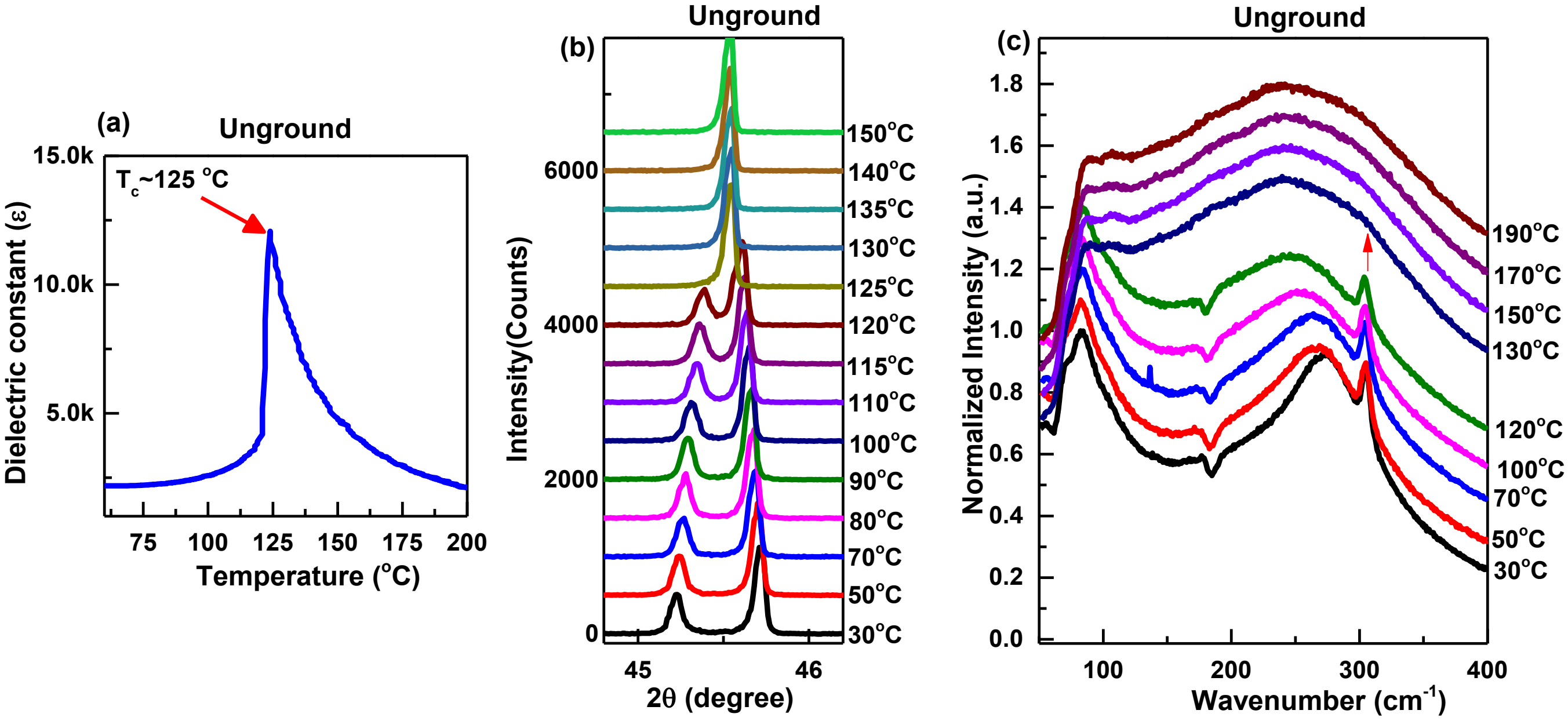

**Figure S17**: **(a)** Temperature-dependent dielectric response of unground $BaTiO_3$ (BT), exhibiting a sharp anomaly at 125 °C, which corresponds to the Curie temperature ($T_c$) of BT. **(b)** Evolution of the $\{200\}_{pc}$ Bragg profile in the X-ray diffraction (XRD) pattern of unground BT, confirming a ferroelectric tetragonal to paraelectric cubic phase transition at 125 °C. This structural transformation is consistent with the dielectric anomaly observed in (a), reaffirming the Curie temperature of BT. **(c)** Temperature-dependent Raman spectra of the unground BT surface. A vibrational mode, identified as $B_1$ + E(LO + TO) at ~300 $cm^{-1}$, is characteristic of the ferroelectric phase, as reported in previous studies. The disappearance of this mode above 120°C suggests that the ferroelectric-to-paraelectric phase transition occurs not only at the macroscopic scale but also at the local scale near the Curie temperature.

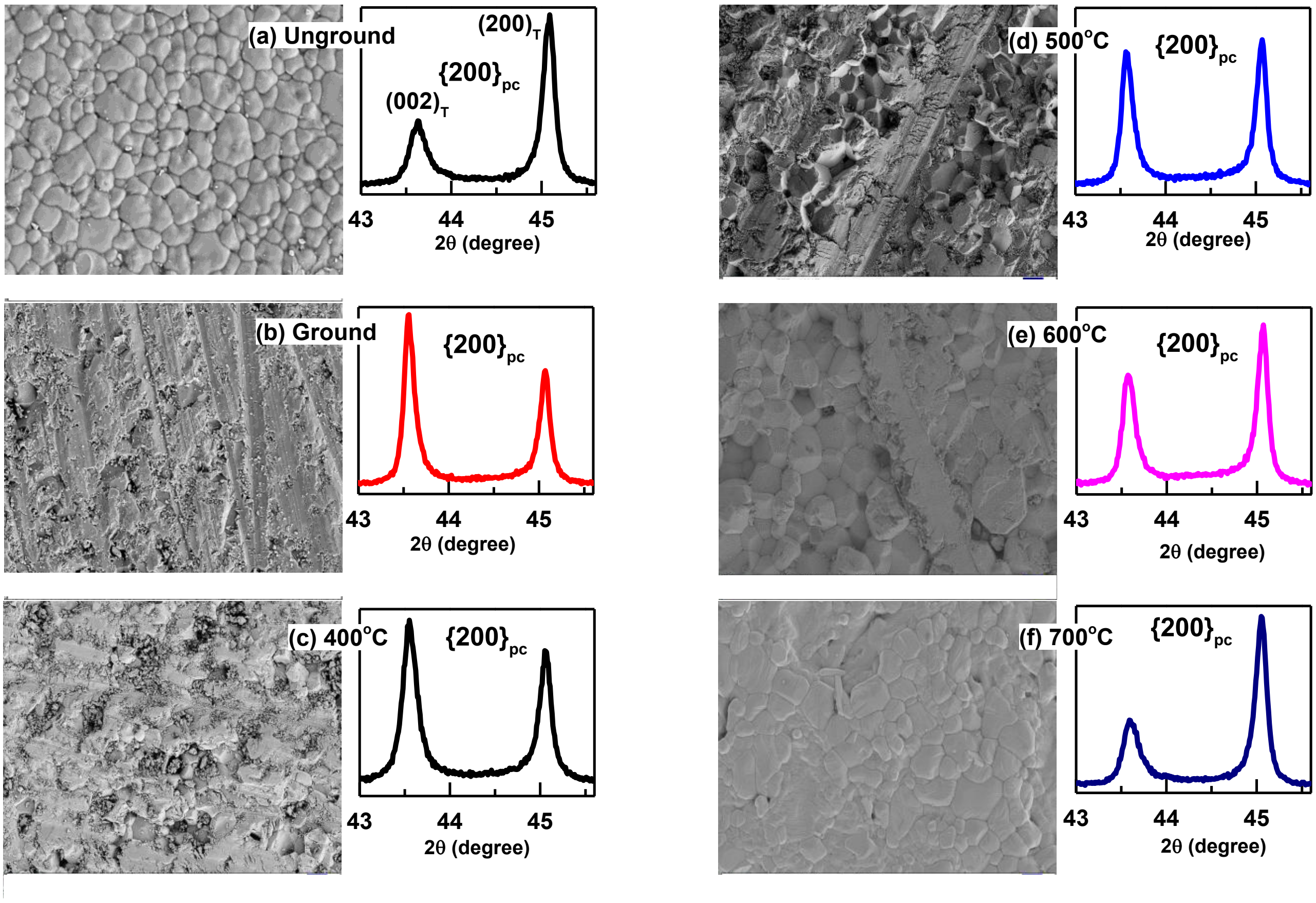

**Figure S18**: **(a–f)** Surface morphology and corresponding X-ray diffraction (XRD) patterns of PZT45 under different surface treatments. **(a)** The scanning electron microscopy (SEM) image of the unground surface reveals well-defined grains, while the {200} Bragg peak in the XRD pattern indicates an untextured domain structure. **(b)** After polishing, grain features are no longer discernible. Notably, polishing induces a significant enhancement in the intensity of the 002 Bragg peak relative to the 200 peak, indicating a substantial increase in the population of *c*-domains oriented out of the surface plane, likely due to residual stress. The SEM images and XRD patterns are further analysed after annealing at various temperatures. After annealing the ground surface at 500°C, the formation of new grains is observed. Annealing at 700°C effectively restores the surface morphology to a state similar to that of the unground sample.

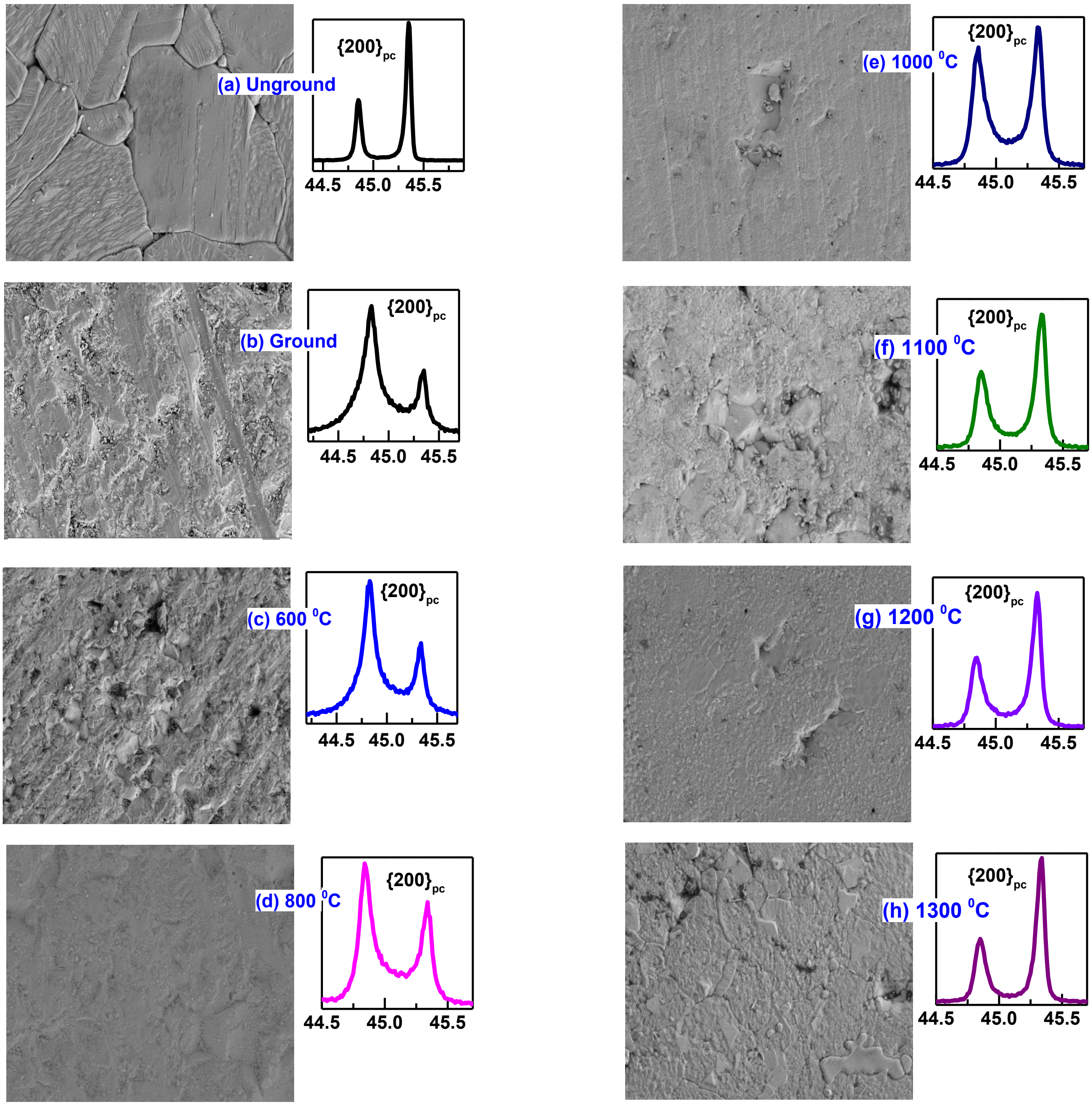

**Figure S19: (a–f)** Surface morphology and corresponding X-ray diffraction (XRD) patterns of $BaTiO_3$ (BT) under different surface treatments. **(a)** The scanning electron microscopy (SEM) image of the unground surface reveals well-defined grains, while the {200} Bragg peak in the XRD pattern indicates an untextured domain structure. **(b)** After polishing, the grain structure is no longer visible. Notably, polishing leads to a significant increase in the intensity of the 002 Bragg peak relative to the 200 peak, suggesting a substantial rise in the population of *c*-domains oriented out of the surface plane, due to residual stress. The SEM images and XRD patterns also capture changes after annealing at different temperatures. At 800 $^{o}$C, new grains begin to form on the ground surface, while annealing above 1200 ºC effectively restores the surface morphology to a state comparable to that of the unground sample.

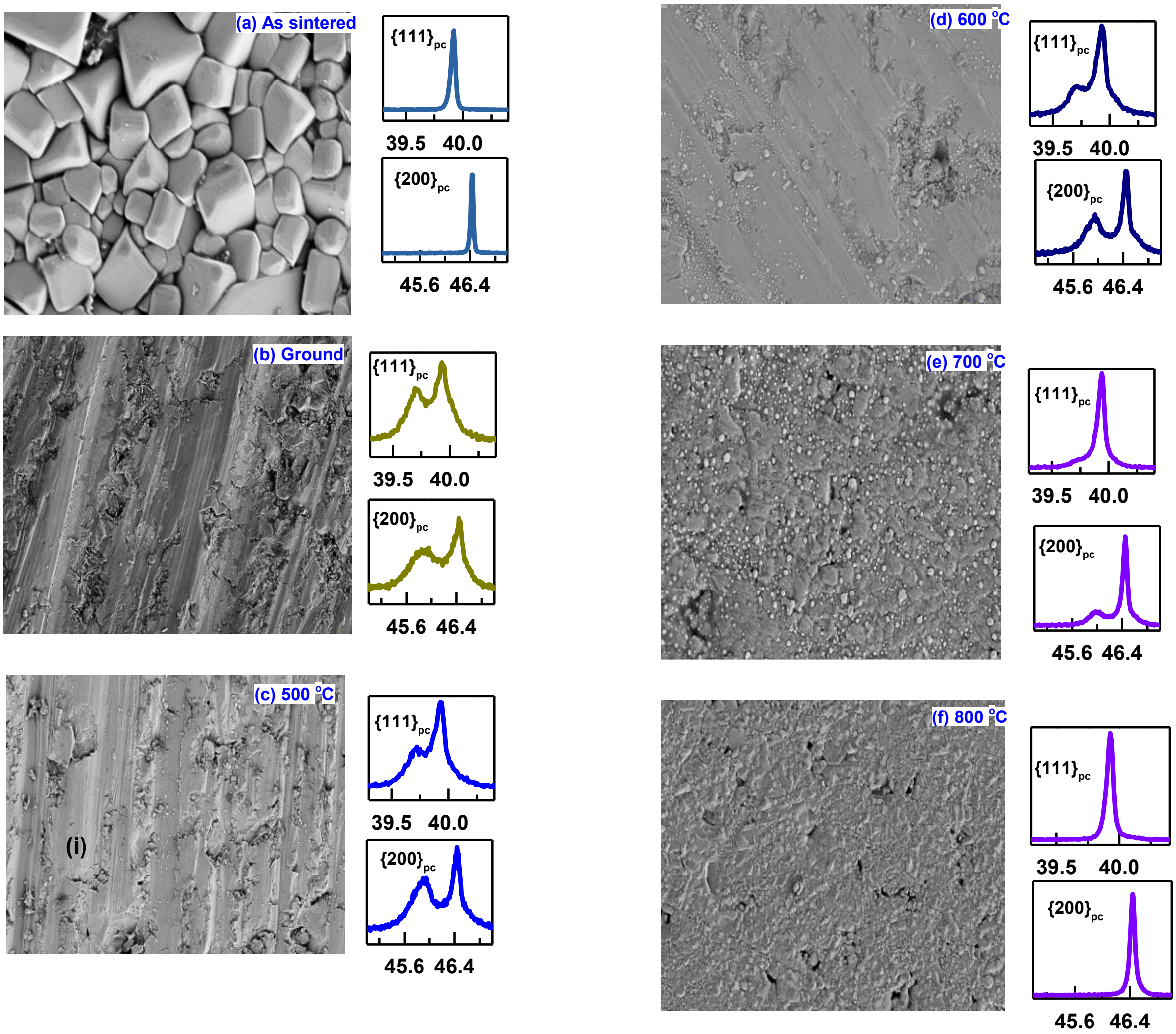

**Figure S20: (a–f)** Surface morphology and corresponding X-ray diffraction (XRD) patterns of non-ergodic relaxor NBT-0.20KBT under different surface treatments. **(a)** The scanning electron microscopy (SEM) image of the unground surface reveals well-defined grains, while the {200}and {111} Bragg peaks in the XRD pattern indicates a cubic like structure. **(b)** After polishing, the grain structure is no longer visible. Notably, polishing leads to splitting of the 002 and 111 Bragg peaks, suggesting structural phase transformation from CL→ mixture of tetragonal + rhombohedral, due to residual stress. The SEM images and XRD patterns also capture changes after annealing at different temperatures. At 600 ºC, new grains begin to form on the ground surface, while annealing above 800 ºC effectively restores the surface morphology to a state comparable to that of the unground sample.

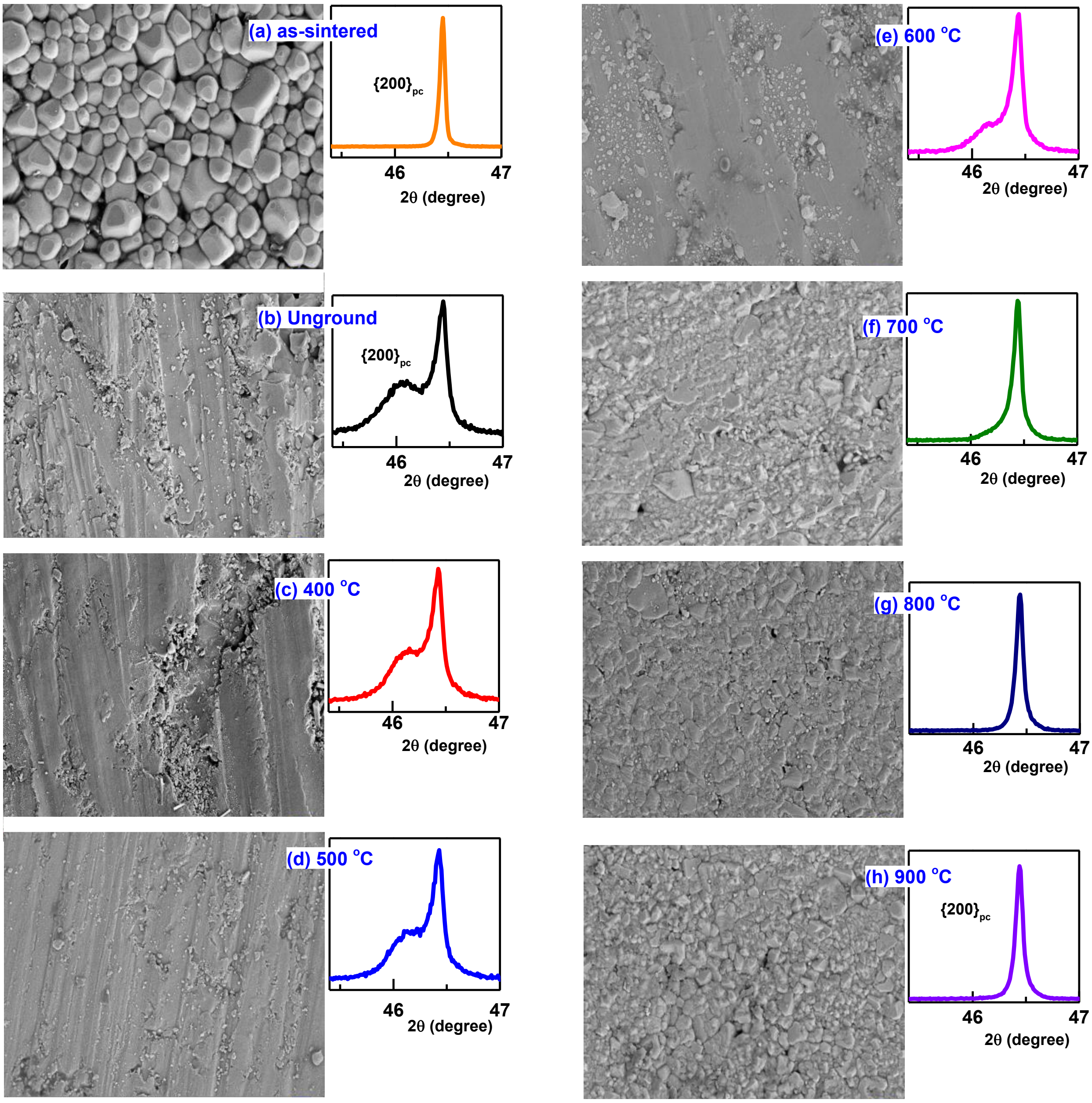

**Figure S21: (a–f)** Surface morphology and corresponding X-ray diffraction (XRD) patterns of ergodic relaxor NBT-0.26ST under different surface treatments. **(a)** The scanning electron microscopy (SEM) image of the unground surface reveals well-defined grains, while the {111} Bragg peak in the XRD pattern indicates a cubic like structure. **(b)** After polishing, the grain structure is no longer visible. Notably, polishing leads to splitting of the 111 Bragg peak, suggesting appearance of ferroelastic distortion, due to residual stress. The SEM images and XRD patterns also capture changes after annealing at different temperatures. At 700 °C, new

grains begin to form on the ground surface, while annealing above 900 $^{o}C$ effectively restores the surface morphology to a state comparable to that of the unground sample.

## Supplementary References

[1] M. Otonicar, J. Park, M. Logar, G. Esteves, J.L. Jones , B. Jancar, Acta Materialia 127 (2017) 319-331,

[2] I. Levin, I. M. Reaney, E.-M. Anton,W. Jo, J. Rödel, J. Pokorny,L. A. Schmitt, H.-J. Kleebe, M. Hinterstein, and J. L. Jones, Phys. Rev. B 87, 024113 (2013).

[3] G. Viola, Y. Tian, C. Yu, Y. Tan, V. Koval, X. Wei, K. L. Choy, H. Yan, Prog. Mater. Sci. 2021, 122, 100837.

[4] Y. Ehara, N. Novak, S. Yasui, M. Itoh, and K.G. Webber, Electric-field-temperature phase diagram of Mn-doped $Bi_{0.5}(Na_{0.9}K_{0.1})_{0.5}TiO_3$ ceramics, Appl. Phys. Lett. 107 (2015) 262903.

[5] G. Dong, H. Fan, L. Liu, P. Ren, Z. Cheng, and S. Zhang, Large electrostrain in $Bi_{1/2}Na_{1/2}TiO_3$-based relaxor ferroelectrics: a case study of $Bi_{1/2}Na_{1/2}TiO_3$-$Bi_{1/2}K_{1/2}TiO_3$-$Bi(Ni_{2/3}Nb_{1/3})O_3$ ceramics, J. Materiomics 7 (2021) 593.

[6] E. Sapper, N. Novak, W. Jo, T. Granzow, and J. Rödel, Electric-field–temperature phase diagram of the ferroelectric relaxor system (1-x) $Bi_{1/2}Na_{1/2}TiO_3$-x$BaTiO_3$ doped with manganese, J. Appl. Phys. 115 (2014) 194104.

[7] X. Liu, J. Zhai, B. Shen, Y. Zhang, P. Li, and B. Liu, Electric-field-temperature phase diagram and electromechanical properties in lead-free $(Na_{0.5}Bi_{0.5})TiO_3$-based incipient piezoelectric ceramics, J. Eur. Ceram. Soc. 37 (2017) 1437–1447.

[8] Liu, G. et al. Phase evolution in (1-$x$)$(Na_{0.5}Bi_{0.5})TiO_3$-$x$$SrTiO_3$ solid solutions: a study focusing on dielectric and ferroelectric characteristics. *J. Materiomics* **6**, 677–691 (2020).

[9] H.-L. Li, Q. Liu, J.-J. Zhou, K. Wang, J.-F. Li, H. Liu, J.-Z. Fang, J. Eur. Ceram. Soc. 36, 2849 (2016).

[10] J.-H. Jeon, J. Eur. Ceram. Soc. 24, 1045 (2004)

[11] A. Paul, J. Sun, J. P. Perdew, and U. V. Waghmare, Phys. Rev. B **95**, 054111 (2017).